\documentclass[prl, twocolumn, superscriptaddress, amsmath,  longbibliography, amssymb, aps]{revtex4-2}

\makeatletter
\let\frontmatter@footnote@produce\frontmatter@footnote@produce@footnote
\makeatother
\usepackage{mathrsfs}
\usepackage{mathtools}
\usepackage{dsfont}
\newcommand{\anh}{\hat{\mathscr{H}}_{\text{anharm}}}
\newcommand{\harm}{\hat{\mathscr{H}}_{\text{harm}}}

\usepackage{xcolor}
\usepackage{amsmath}
\usepackage{amssymb}
\usepackage{dcolumn}
\usepackage{physics}
\usepackage{graphicx}
\usepackage{bm}
\usepackage{hyperref}
\usepackage[mathlines]{lineno}

\usepackage{xcolor}
\newcommand{\eps}{\varepsilon}

\newcommand{\mb}[1]{\mathbf{#1}}
\newcommand{\BB}{\mathcal{B}}

\newcommand{\appropto}{\mathrel{\vcenter{
  \offinterlineskip\halign{\hfil$##$\cr
    \propto\cr\noalign{\kern2pt}\sim\cr\noalign{\kern-2pt}}}}}

\hypersetup{
    colorlinks=true,
    linkcolor=blue,
    filecolor=blue,      
    urlcolor=blue,
    citecolor=blue
    }
\newcommand{\Eph}{\Delta \mathscr{H}^{\text{e-ph}}}

\makeatletter
  \renewcommand{\footnoterule}{%
    \kern-1pt
    \hrule width 0.5in
    \kern 2.6pt}
  \makeatother

\begin{document}

\preprint{APS/123-QED}

\title{Multidimensional and Anharmonic Effects on Carrier Capture Rates at Point Defects}

\author{Akilan Sankaran}
\email[Correspondence: ]{akilansankaran@college.harvard.edu}
\affiliation{Sandia National Laboratories, Albuquerque, New Mexico 87185, USA}
\affiliation{Harvard University, Cambridge, MA 02138, USA}

\author{Normand A. Modine}
\author{Stephen R. Lee}
\author{William R. Wampler}
\affiliation{Sandia National Laboratories, Albuquerque, New Mexico 87185, USA}

\date{\today}

\begin{abstract}
First-principles treatments of nonradiative capture at point defects that reduce the vibrational problem to a single harmonic coordinate often deviate from experiment by orders of magnitude. Here, we retain multidimensional, anharmonic structure, deriving high- and low-temperature forms and all-temperature interpolants in a small set of defect parameters. In high-temperature regimes, capture follows an Arrhenius form, with energy barrier set by the minimum crossing point of energy surfaces; applied to CdTe:$V_{\rm Cd}$, our methods raise hole-capture rates by $10^7$ over one-coordinate values.
\end{abstract}

\maketitle

    Nonradiative carrier capture at deep-level point defects determines minority-carrier lifetimes through the Shockley-Read-Hall mechanism \cite{Shockley1952, Hall1952}. Carrier lifetimes, in turn, govern the performance of optoelectronic and energy-conversion technologies, including light-emitting diodes \cite{Weisbuch2015, Dreyer2016APL, David2019Quantum}, solar cells \cite{Stranks2014, Kim2020EES, ShockleyQueisser1961}, photodetectors \cite{Rogalski2005}, and single-photon emitters \cite{Dreyer2018ARMR, Wolfowicz2021}. The crucial microscopic quantity is the capture coefficient $C_p$, the rate at which a defect captures a free carrier \cite{HenryLang1977, Alkauskas2014, Abakumov1991, Shi2015, Alkauskas2016JAP, Das2020, Kirchartz2018}. At deep defects, capture proceeds predominantly through multiphonon emission, transferring the transition energy into the lattice nonradiatively \cite{Lax1960, HuangRhys1950, Abakumov1991, HenryLang1977, Alkauskas2014}. Since experimental capture cross-sections are rarely resolved unambiguously \cite{Reshchikov2011, Tsuchiya2011, Lang1974, Capan2018SiC, Vasilev2024Ga2O3, Blood1992}, first-principles theory has become essential to evaluate $C_p$ \cite{ShiWang2012, Alkauskas2014, Kim2019, Wickramaratne2018}.

    The multiphonon framework for capture was established decades prior \cite{HuangRhys1950, HenryLang1977}; carriers are captured as the lattice dissipates transition energies $E_t$ into vibrations, and the rate is a thermally averaged Franck-Condon line shape \cite{HenryLang1977, KuboToyozawa1955, Englman01021970}. For a single harmonic configuration coordinate, Henry and Lang showed the lattice behaves classically at high-temperature, and $C_p(T) \propto T^{-1/2} e^{-E_B/k_B T}$, with energy barrier $E_B$ evaluated at the lowest crossing point of potential energy surfaces \cite{HenryLang1977, ShiWang2012, Alkauskas2014}.

  First-principles treatments of $C_p$ harnessing density functional theory (DFT) are now in widespread use \cite{ShiWang2012,Alkauskas2014, Shaui2011, turiansky2021nonrad}. Prior treatments rely on two simplifying approximations. First, the multidimensional lattice relaxation is collapsed onto a single effective configuration coordinate, either taken to be harmonic \cite{Alkauskas2014, ShiWang2012, turiansky2021nonrad} or second, equal curvatures of potential energy surfaces are assumed \cite{Alkauskas2014NJP, Razinkovas2021}. Both approximations are difficult to justify at strongly coupled, spatially localized centers \cite{ShiWang2012}, where several vibrational modes contribute towards relaxation and anharmonicity may be pronounced \cite{Kim2019}. It thereby remains unclear how multidimensionality and anharmonicity can be incorporated in calculations of $C_p$.

\begin{figure}[t]
    \centering
    \includegraphics[width=\linewidth]{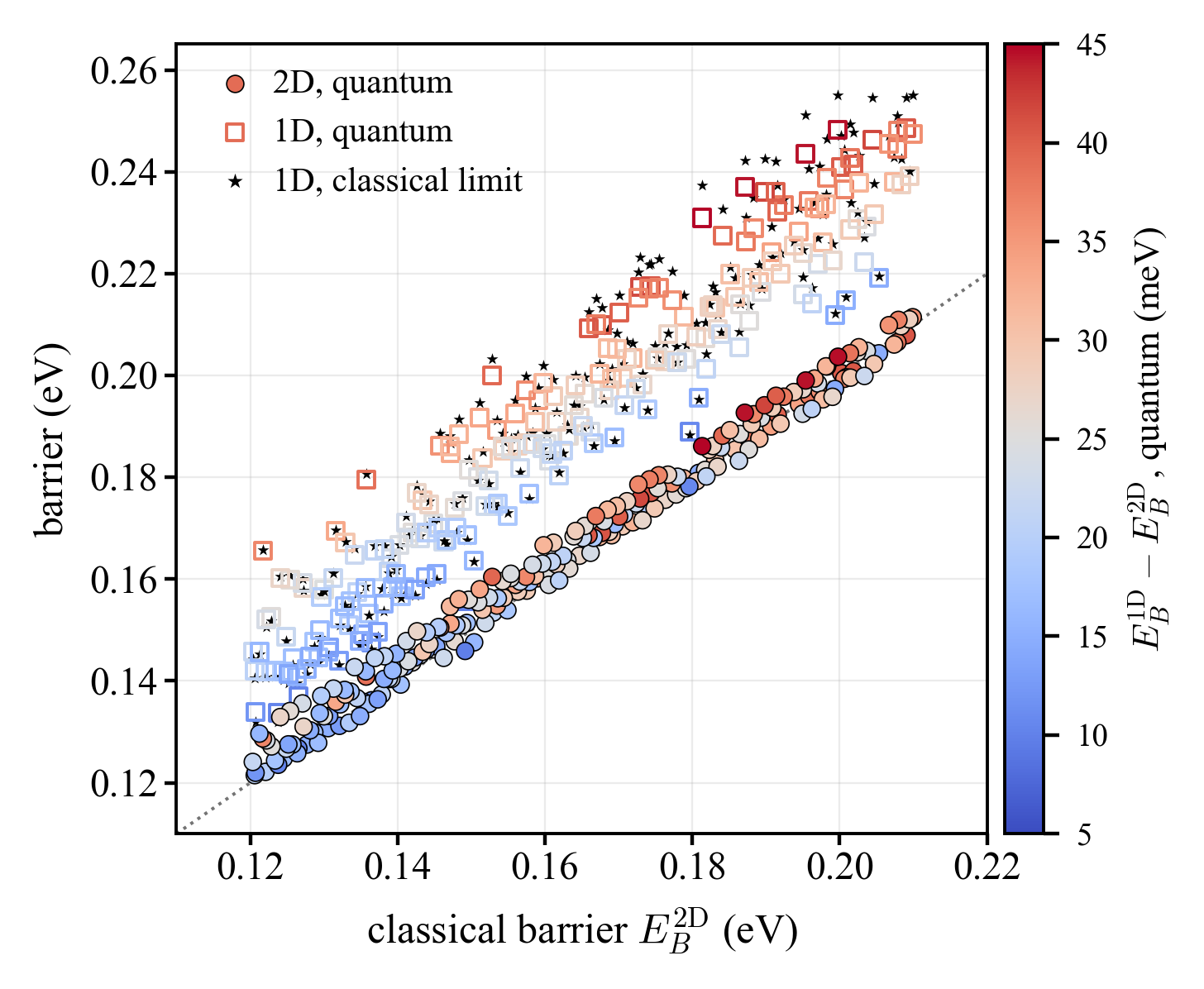}
    \caption{Fitted against classical barriers, from slopes of $\ln(C_p\sqrt{T})$ against $1/k_BT$, on $223$ anharmonic surfaces, for 2D quantum (circles), 1D quantum (squares) and 1D classical (stars) rates. Parameters sample from $\hbar\omega\in[21,39]$~meV, $|\kappa_3|\le0.001$, $\kappa_4=0.001$~eV/(amu$^{1/2}$\AA)$^n$, couplings $c_1\delta x^2\delta y+c_2\delta x\delta y^2$ with $c_1,c_2\in[-0.003,0.003]$~eV/(amu$^{1/2}$\AA)$^3$, and $E_t\in[0.45,0.81]$~eV.}
    \label{fig:bigdeal}
\end{figure}

\begin{figure}[t]
    \centering
    \includegraphics[width=0.9\linewidth]{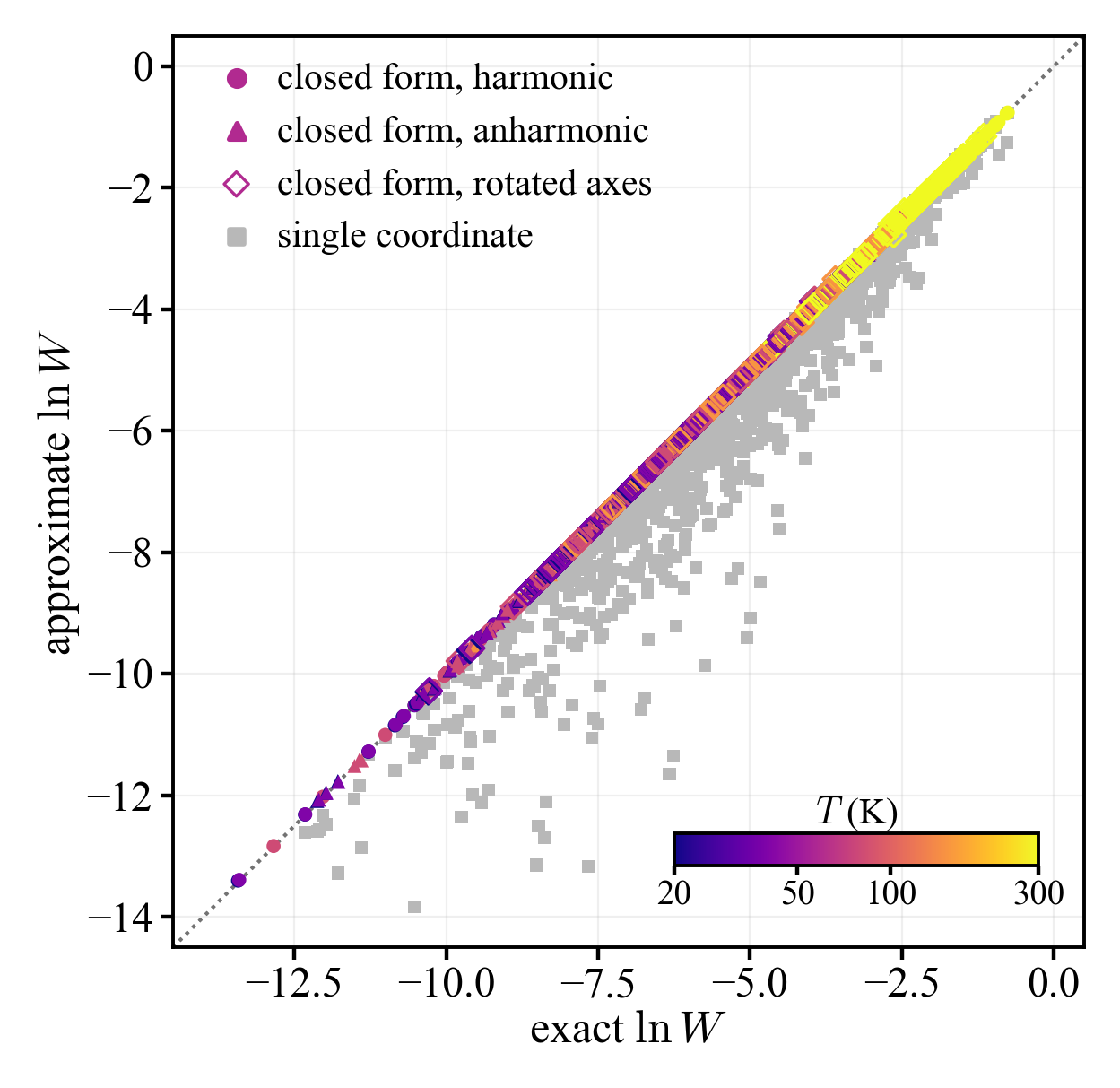}
        \caption{Closed form against exact $\ln(W)$ (Eq.~\ref{eq:multidim-cp}) and a single-coordinate approximation on $145$ harmonic, $150$ anharmonic, and $114$ rotated surfaces; median deviations are $0.005$ on separable and $0.001$ on rotated surfaces, and $-0.32$ for the single-coordinate approximation. Parameters sample from $\hbar\omega_i\in[20,40]$~meV, $\omega_f/\omega_i\in[0.75,1.33]$, $E_{r,d}\in[0.04,0.18]$~eV, $E_t\in[0.45,0.90]$~eV, $|\kappa_3|\le0.006, \kappa_4\le0.0015$~eV/(amu$^{1/2}$\AA)$^4$.}
    \label{fig:lowT-parity}
\end{figure}

  In this Letter, we evaluate $C_p$ without either simplification by expanding the vibrational eigenstates of anharmonic, multidimensional surfaces in a harmonic-oscillator basis. Besides demonstrating that high-temperature capture continues to be governed by a properly defined $E_B$, which often lies significantly below its one-dimensional analog (Fig.~\ref{fig:bigdeal}), we derive low- and intermediate-temperature approximations with energy partitioned between accepting modes (Fig.~\ref{fig:lowT-parity}). These expressions require only a few defect parameters, avoiding potentially intractable mappings of multidimensional, anharmonic potential energy surfaces. Upon application to CdTe:$V_{\rm Cd}$ \cite{Kavanagh2021}, multidimensional and anharmonic corrections dramatically modify $C_p$ at operating temperatures.
    
  \textit{Theory}. Nonradiative capture is driven by electron-phonon coupling, the variation of the electronic Hamiltonian with the nuclear coordinate, producing transitions between initial ($i$) and final ($f$) electronic states. To first order, Fermi's golden rule gives
  \begin{equation}
C_p = \frac{2\pi}{\hbar}\sum_{m,n} w_m |\langle \Psi_{i,m} |\Eph|\Psi_{f,n} \rangle|^2 \delta_m^n, \label{eq-start}
\end{equation}
  for vibronic states $\Psi$, thermal occupations $w_m$ of vibrational levels $m$, $\Eph$ the electron-phonon perturbation, and $\delta_m^n \equiv \delta(E_{i,m} - E_{f,n})$.

  Under the Born-Oppenheimer approximation, vibronic states $\Psi$ factor into electronic ($\psi$) and ionic ($\chi$) wavefunctions \cite{BornOppenheimer1927}. Following Alkauskas \cite{Alkauskas2014}, we take the electron-phonon coupling as linear in displacement $Q_0$ about the ground-state center. The resulting electronic matrix element $W_{if} \equiv \langle\psi_i|\partial\hat H/\partial Q|\psi_f\rangle$ factors out of the sum:
  \begin{align}
  \label{alk-cp}
  C_p = \frac{2\pi g V}{\hbar} |W_{if}|^2 \underbrace{\sum_{m,n} w_m |\langle\chi_{i,m}| Q{-}Q_0 |\chi_{f,n}\rangle|^2 \delta_m^n}_{W(T)},\end{align}
  with $g$ the defect degeneracy, $V$ the supercell volume, and $W_{if}$ evaluated through DFT \cite{Alkauskas2014, turiansky2021nonrad, Hohenberg1964, Kohn1965}. Temperature-dependence of $C_p$ lies in the thermally averaged \textit{vibrational line-shape} $W(T)$, whose conventional evaluation assumes a single harmonic effective coordinate $Q$. We retain \eqref{alk-cp} yet evaluate $W(T)$ under neither assumption.

   In the one-dimensional case, we evaluate the overlap $O_{m,n} \equiv \langle\chi_{i,m}| Q-Q_0 |\chi_{f,n}\rangle$ of (Eq.~\ref{alk-cp}) in harmonic-oscillator bases $\BB_i = \{\psi_{i,\alpha}\}$ and $\BB_f = \{\psi_{f,\beta}\}$. With the initial well displaced to $Q_0$ and raised by the \textit{trap energy} $E_t$ (the separation of the minima of the initial and final PES), the harmonic initial and final Hamiltonians are $\harm^i = \frac{\hat p^2}{2m} +E_t +  \frac{1}{2} k_i (\hat Q - Q_0)^2$ and $\harm^f = \frac{\hat p^2}{2m} + \frac{1}{2} k_f \hat Q^2$, with curvatures $k_{i,f}=2\alpha(\hbar\omega_{i,f})^2$ for $\alpha = 1/(2\hbar^2)$. A general anharmonic surface adds higher-order terms, with $\anh^{i, f} = \harm^{i, f} + \sum_{j\ge 3} \kappa_j (\hat Q - Q_0)^j$. In their respective bases, each $\anh^{i, f}$ separates into a diagonal harmonic component and a polynomial correction in the tridiagonal matrix $\hat{Q}$, such that $\anh$ is a sparse banded matrix. A single diagonalization thereby yields anharmonic eigenstates $\chi_{i,m}, \chi_{f,n}$ in bases $\BB_i, \BB_f$.

  Inserting displaced initial states $\psi_{i, \delta} \subset \BB_i$ in $O_{m,n} = \langle\chi_{i,m}| Q-Q_0 |\chi_{f,n}\rangle$ to absorb $(\hat{Q}-Q_0)$ gives
  \begin{align}
      O_{m,n}
      = \!\!\sum_{\alpha,\beta,\delta}\!\!
      \langle \chi_{i,m} | \psi_{i,\alpha} \rangle\,
      \langle \psi_{i,\alpha} | \hat Q - Q_0 | \psi_{i,\delta} \rangle\,
      R(\delta,\beta)\,
      \langle \psi_{f,\beta} | \chi_{f,n} \rangle
  \label{eq:overlap-full}
  \end{align}
  where $R(\delta,\beta) = \langle \psi_{i,\delta} | \psi_{f,\beta} \rangle$ is the overlap of two displaced eigenstates of curvatures $\omega_i, \omega_f$; each $R(\delta, \beta)$ is evaluated as
  \begin{align}
      R(\delta,\beta) = (-1)^\beta e^{-\gamma^2/4}\sqrt{\tfrac{\delta!\beta!}{2^{\delta+\beta}}}\sum_{r}\frac{(-2)^r\gamma^{\delta+\beta-2r}}{r!(\delta{-}r)!(\beta{-}r)!}
  \label{eq:smith}
  \end{align}
  at equal curvature ~\cite{Hutchisson1930}, with $\gamma = Q_0\sqrt{\alpha}$; for unequal curvature, overlaps $R(\delta,0), R(0,\beta)$ follow from Ansbacher \cite{Ansbacher1959} and the
  general element from curvature-weighted recursion \cite{Manneback1951, Doktorov1977}, such that $O_{m,n}$ may be evaluated explicitly.

  We now remove the reduction to a single configuration coordinate, taking the lattice relaxation along $D$ accepting modes $Q_d$, for $d \in \{1, \dotsc, D\}$. We take the initial and final PES to be sums of single-mode surfaces, each displaced and anisotropic, such that $V_i(\mathbf{Q}) = E_t + \sum_{d=1}^{D} \alpha (\hbar\omega_{id})^2 (Q_d - Q_{0d})^2$ and analogously for $V_f(\textbf{Q})$, with displacements $Q_{0d}$, curvatures $\{\omega_{id}, \omega_{fd}\}$, and reorganization energies $E_{r,d} = \alpha(\hbar\omega_{fd})^2 Q_{0d}^2$ \cite{Alkauskas2014, turiansky2021nonrad}. A general anharmonic surface adds single-mode terms $\sum_{j\ge 3}\kappa_{jd} (Q_d - Q_{0d})^j$. Absent inter-mode coupling, the vibrational Hamiltonian separates as a sum of single-dimensional terms $ \hat{\mathscr{H}}_{\text{anharm}}^{(i)} = \sum_{d=1}^{D} \hat{\mathscr{H}}_{\text{anharm}, d}^{(i)} \otimes \bigotimes_{d'\neq d} \mathds{1}_{d'},$ with product eigenstates $\chi_{i,\mathbf{m}}(\mathbf{Q}) = \prod_{d=1}^{D} \chi^{(d)}_{i,m_d}(Q_d)$, indexed by $\textbf{m} = (m_1, \dotsc, m_D)$, with energies $E_{i,\mathbf{m}} = E_t + \sum_{d=1}^{D} \varepsilon^{(d)}_{i,m_d}$, and analogously for the final surface. Inter-mode terms such as $Q_xQ_y$ or $Q_x^2Q_y$ are products of single-mode banded matrices, so the coupled Hamiltonian is diagonalized in the product basis.
  
  With $D$ modes, the electron-phonon coupling $\Eph$ is a sum of single-mode
  displacements, $\Eph = \sum_{d=1}^{D} g_d\,(Q_d - Q_{0d})$, with coupling constants $g_d = \left\langle \psi_i \left| \frac{\partial \hat H}{\partial Q_d} \right| \psi_f \right\rangle$. Writing the single-mode \emph{active} ($Q - Q_0$-weighted) and \emph{spectator} overlaps as
  \begin{align}
        \label{eq:overlap-contribution-active}
      O_d(m_d,n_d) &= \langle \chi^{(d)}_{i,m_d} | Q_d - Q_{0d} |
      \chi^{(d)}_{f,n_d} \rangle ,\\
        \label{eq:overlap-contribution-spectator}
      S_d(m_d,n_d) &= \langle \chi^{(d)}_{i,m_d} | \chi^{(d)}_{f,n_d} \rangle,
  \end{align}
  the vibrational matrix element $O_{\textbf{m},\textbf{n}}$ decomposes into a single term per vibrational mode:
  \begin{align}
  \mathcal{O}_{\mathbf{m},\mathbf{n}} = \sum_d \left[ g_d\, O_d(m_d,n_d)
  \prod_{d'\neq d} S_{d'}(m_{d'},n_{d'}) \right].
  \label{eq:sep-matrix-elem}
  \end{align}
  The coupling constants $g_d$ thus weight distinct active and spectator contributions, so that $C_p$ probes coupling anisotropy.

  The capture coefficient retains the form of (\ref{eq-start}-\ref{alk-cp}) with thermal weight $w_{\mathbf{m}} = \prod_d w_{m_d}$ factorizing across modes:
  \begin{align}
      C_p = \frac{2\pi g V}{\hbar} \sum_{\mathbf{m}} w_{\mathbf{m}}
      \sum_{\mathbf{n}} \big| \mathcal{O}_{\mathbf{m},\mathbf{n}} \big|^2\,
      \delta\!\left( E_{i,\mathbf{m}} - E_{f,\mathbf{n}} \right).
  \label{eq:multidim-cp}
  \end{align}
  For $D > 1$, rather than $E_{i,\mathbf{m}} = E_{f,\mathbf{n}}$ fixing a single final level, energy conservation permits multiple partitions of $E_t$ among $D$ occupations, which we evaluate by fixing $D-1$ occupations and interpolating the remaining matrix element; this effect has \textit{no one-dimensional analog} and enables multidimensional effects on $C_p$ via (\ref{eq:overlap-contribution-active}-\ref{eq:multidim-cp}).
        
  \textit{High-temperature Limit}. 
  
  At high temperature, the vibrating defect lattice crosses classically from initial ($V_i$) to final $(V_f$) surfaces along the curve $S \equiv \{\mathbf{Q}:V_i(\mathbf{Q})=V_f(\mathbf{Q})\}$, and the barrier energy is the lowest energy on $S$ above the initial minimum, $E_B = \min_{\textbf{Q}} (V_i(\textbf{Q})\big|_{\textbf{Q} \in S}) - V_i(\textbf{Q}_0)$. Stationarity along the curve requires $\nabla V_i\parallel\nabla V_f$ at the critical coordinate $\mathbf{Q}^\ast \in S$. For energy surfaces with equal curvature in each dimension, $\mathbf{Q}^\ast$ lies on the ray $\mb{R}$ connecting minima of $V_i, V_f$, giving the Henry-Lang form~\cite{HenryLang1977}
    \begin{align}
      E_B=\frac{(E_t-E_{r})^2}{4E_{r}},
      \qquad C_p\propto T^{-1/2}\,e^{-E_B/k_BT}.
      \label{eq:EB-marcus}
    \end{align}
When initial and final curvatures differ, the minimum-crossing point $\textbf{Q} = \textbf{Q}^*$ is driven off $\mb{R}$ toward the softer mode, lowering $E_B$; thus, since $\textbf{Q}^*$ minimizes $V_i$ over the curve $S$, the higher-dimensional barrier $E_B^{2D}$ is bounded above by $E_B^{1D}$, the barrier from the single-coordinate calculation along $\textbf{R}$.

        To probe Eq.~(\ref{eq:EB-marcus}) in multidimensional settings, we compute capture rates across $223$ surfaces with cubic and quartic terms in vibrational modes together with inter-mode coupling $c_1\,\delta x^2\delta y + c_2\,\delta x\,\delta y^2$ about each minimum and calculate effective barriers by fitting $\ln(C_p\sqrt{T})$ against $1/(k_BT)$ over $400$--$1500$~K. Figure~\ref{fig:bigdeal} compares such results with classical barriers $E_B^{2D}$ and $E_B^{1D}$ and effective barriers from one-dimensional quantum calculations. We find excellent agreement between $E_B^{2D}$ and the full quantum calculations (average deviations of $2.1 \pm 2.8$~meV), indicating that, irrespective of anharmonicity, inter-mode coupling, and dimensionality, high-temperature capture can be approximated by $C_p \propto T^{-1/2} \exp(-E_B/k_BT)$, where the barrier $E_B$ is obtained from the multidimensional minimum-crossing point $\mathbf{Q}^\ast$. By contrast, quantum and classical one-dimensional barriers agree well with each other (within $3$~meV) but lie a median of $30$~meV above the two-dimensional barriers, as expected from the geometry of the potential energy surfaces.

\vspace{\baselineskip}

  \textit{Low-temperature limits (one-dimensional case).} 
  
  Given that the barrier $E_B$ governs high-temperature capture, we now turn to low-temperature rates. For one dimension, only the vibrational ground state is occupied, and Eq.~\eqref{alk-cp} invokes one final level $n=E_t/\hbar\omega_f$, by energy conservation. For equal curvature, $\omega = \omega_i = \omega_f$, the Franck-Condon overlap $S(0,n)$ of Eq.~\eqref{eq:overlap-contribution-spectator} gives $|S(0,n)|^2=e^{-S}S^{n}/n!$, where $S=E_r/\hbar\omega$ is the Huang-Rhys factor, the average number of phonons emitted upon relaxation. Under Stirling's approximation,
  \begin{align}
    \ln |S(0,n)|^2 \!\approx\! \frac{E_t - E_r - E_t \ln\frac{E_t}{E_r}}{\hbar \omega} - \frac{\ln\left( \frac{2 \pi E_t}{\hbar \omega} \right)}{2}.
    \label{eq:gap-law}
  \end{align}
  The coupling $Q-Q_0=(\hat a_i+\hat a_i^\dagger)/\sqrt2\xi$, with $\xi^2=2\alpha\hbar\omega$, raises the ground state by one quantum, so that the active overlap (Eq.~\eqref{eq:overlap-contribution-active}) is $O(0,n)=\langle\chi_{i,1}|\chi_{f,n}\rangle/\sqrt2\xi\approx(n-S)\,S(0,n)/\xi\sqrt{2S}$. Since $W_0\equiv W(0)=|O(0,n)|^2$, we obtain $\ln(W_0)$ from (\ref{eq:gap-law}) by
  \begin{align}
   \ln W_0 = \frac{E_t - E_r - E_t \ln\tfrac{E_t}{E_r}}{\hbar\omega} + 2\ln\Bigl|\frac{E_t - E_r}{\hbar\omega}\Bigr| + \mathscr{C},
    \label{eq:lowT-1d}
  \end{align}
  where $\mathscr{C} = -\tfrac{1}{2}\ln(2\pi E_t/\hbar\omega) - \ln(E_r/\hbar\omega)$ varies slowly in $E_t - E_r$. The first term in Eq.~\eqref{eq:lowT-1d} is the emission probability (Eq.~\eqref{eq:gap-law}); the second arises from the coupling $Q-Q_0$ and describes quanta emitted beyond the number from ordinary relaxation. Eq.~\eqref{eq:lowT-1d} reproduces $\ln(W)$ over $E_t - E_r \in [0.10, 0.80] \text{ eV}$ with a mean-square residual of $0.018$, compared to $1.04$ for Eq.~\eqref{eq:gap-law}, so the coupling $(Q-Q_0)$ affects $W_0$ to leading order. Under anisotropy, Eq.~\eqref{eq:lowT-1d} holds with $\hbar\omega\to\hbar\omega_f$ and an additional factor $\sqrt{2\sqrt{\omega_i\omega_f}/(\omega_i+\omega_f)}$ within the slowly varying $\mathscr{C}$; the low-temperature rate is hence nearly insensitive to the initial curvature, whereas this curvature lowers $E_B$ at high-temperature.

   \textit{Low-temperature limits (multidimensional case).} 
    
    For $D > 1$ accepting modes, the released energy $E_t$ partitions into $D$ vibrational modes as $E_t=\sum_dE_d$, with $E_d=n_d\hbar\omega_d$ emitted into mode $d$. Each term of Eq.~\eqref{eq:sep-matrix-elem} contains the Franck-Condon overlap of every mode, so that $\mathcal{O}_{0,\mathbf n}=\bigl(\prod_d S_d(0,n_d)\bigr)L$, where $L=\sum_d g_d b_d$ and $b_d=(E_d - E_{r,d})/(2 \hbar \omega_d \sqrt{\alpha E_{r,d}})$ is the one-dimensional factor of Eq.~\eqref{eq:lowT-1d} in mode $d$. Eq.~\eqref{eq:multidim-cp} then gives
    \begin{align}
     W_0^{(D)}=\!\!\!\sum_{\sum_d\hbar\omega_d n_d=E_t}\!\!\! \Bigl(\prod_d \frac{e^{-S_d}S_d^{\,n_d}}{n_d!}\Bigr) \Bigl[\sum_d g_d b_d(n_d)\Bigr]^2.
      \label{eq:exactD}
    \end{align}
    Applying Stirling's approximation to each Huang-Rhys weight as in Eq.~\eqref{eq:gap-law}, the logarithm of the joint emission probability $\prod_d e^{-S_d}\frac{S_d^{\,n_d}}{n_d!}$ collapses into one-dimensional emission probabilities at energies $E_d$:
    \begin{align}
       \ln\left(\prod_d\frac{  e^{-S_d}S_d^{\,n_d}}{n_d!} \right) \!\simeq \! \sum_d
      \frac{E_d-E_{r,d}-E_d\ln(\frac{E_d}{E_{r,d}})}{\hbar \omega_d}
      \label{eq:gD}
    \end{align}
    Writing the right-hand side as $\mathcal{G}(\{E_d\})$ for partitions $\{E_d\}$, we approximate the sum in \eqref{eq:exactD} (over partitions) by its saddle point, since $L^2$ is slowly varying near the dominant partition. This saddle point lies at the partition that maximizes $\mathcal G$ at fixed $\sum_dE_d=E_t$, which gives a single Lagrange multiplier $\lambda$ such that $\ln(E_d/E_{r,d})/\hbar\omega_d=\lambda$ for all $d$, forcing $E_d=E_{r,d}\,e^{\hbar\omega_d\lambda}$ and $\sum_dE_{r,d}\,e^{\hbar\omega_d\lambda}=E_t $. Finally, a Gaussian integral over local fluctuations around the optimal partition gives our low-temperature result:
\begin{align}
  \ln W_0^{(D)}\approx{}&\sum_d\frac{E_d-E_{r,d}}{\hbar\omega_d}-\lambda E_t-\tfrac12\ln\Bigl(2\pi\textstyle\sum_d\hbar\omega_dE_d\Bigr)\nonumber\\
  &+\ln\bigl[(L^\ast)^2+\mathrm{Var}(L)\bigr],
  \label{eq:contD}
\end{align}
where $L^\ast$ is $L$ at the optimal partition and $\mathrm{Var}(L)$ is the variance over nearby partitions (End Matter). Given the parameters  $(E_t,E_{r,d},\hbar\omega_d,g_d)_{d = 1}^{D}$, it is straightforward to solve for $\lambda$ and evaluate Equation~\eqref{eq:contD}, which reduces to Eq.~\eqref{eq:lowT-1d} for $D=1$ and becomes explicit for $D = 2$ (End Matter). The first term in Equation~\eqref{eq:contD} describes emission probabilities at the maximum $\mathcal G^\ast(\{E_d\})$ from Eq.~\eqref{eq:gD}; the prefactor reflects variation among nearby partitions through $\sum_d\hbar\omega_dE_d$; and $\langle L^2\rangle=(L^\ast)^2+\mathrm{Var}(L)$ captures mode-dependent couplings. Fig.~\ref{fig:lowT-parity} illustrates that, when extended for unequal curvature and anharmonicity, the low-temperature form (Eq.~\eqref{eq:contD}) reproduces the exact rate from $20$ to $300$~K with median deviations under $0.005$ in $\ln(W)$ across $409$ separable and rotated surfaces, whereas a single effective coordinate deviates by $-0.32$ due to absence of mode-by-mode partitioning. Neglecting $XY$ terms on coupled surfaces gives discrepancies of up to $10$ in $\ln(W)$.

\textit{Mid-temperature interpolation.} 

We derive an intermediate-temperature line shape, Eq.~\eqref{eq:lnWD}, that reduces to Eqs.~\eqref{eq:contD} and \eqref{eq:EB-marcus} in low- and high-temperature limits. Such a form is necessary as accepting modes at deep defects have energies $\hbar\omega_d$ of order $k_BT$ at operating temperatures, so that stiff modes retain quantum character while soft modes behave classically.

At finite temperature, evaluating $|\mathcal{O}|^2$ requires three line shapes per mode, namely the \textit{spectator} $W_{\rm sp}^d(p,\tau)=\!\sum_m w_m|S_d(m,m{+}p)|^2$ for $\tau := k_BT $; \textit{active} $W_{\rm act}^d=\!\sum_m w_m|O_d(m,m{+}p)|^2$; and \textit{cross-term} overlaps $ W_{\rm c}^d=\!\sum_m w_m O_d S_d$, with net energy release $p \equiv E_d/\hbar \omega_d$. Since $\mathcal{O}_{\textbf{m}, \textbf{n}}$ in \eqref{eq:sep-matrix-elem} contains $O_d$ in one mode and $S_d$ in the others, the thermal average of $|\mathcal{O}|^2$ in Eq.~(\ref{eq:multidim-cp}) gives
    \begin{align}
      W_D=\!\sum_{\{p_d\}}\!\prod_{d'}W_{\rm sp}^{d'}\Bigl[\sum_d g_d^2\frac{W_{\rm act}^d}{W_{\rm sp}^d}+\!\sum_{d\ne e}\!g_dg_e\frac{W_{\rm c}^dW_{\rm c}^e}{W_{\rm sp}^dW_{\rm sp}^e}\Bigr]
    \label{eq:partition-sum}
    \end{align}
    subject to $\sum_d\hbar\omega_d p_d=E_t$. For identical per-mode frequencies on initial and final surfaces, the active overlap is proportional to the spectator overlap, with $W_{\rm act}^d=b_d^2 W_{\rm sp}^d$ and $W_{\rm c}^d=-b_d W_{\rm sp}^d$. The summand in Eq.~\eqref{eq:partition-sum} collapses to $L^2\prod_d W_{\rm sp}^d$; hence, as in the low-temperature case, the coupling enters only through $L = \sum_{d} g_d b_d$, and $W_D(\tau)$ is a convolution of Huang-Rhys line shapes
        \begin{figure}[!t]
        \centering        \includegraphics[width=\linewidth]{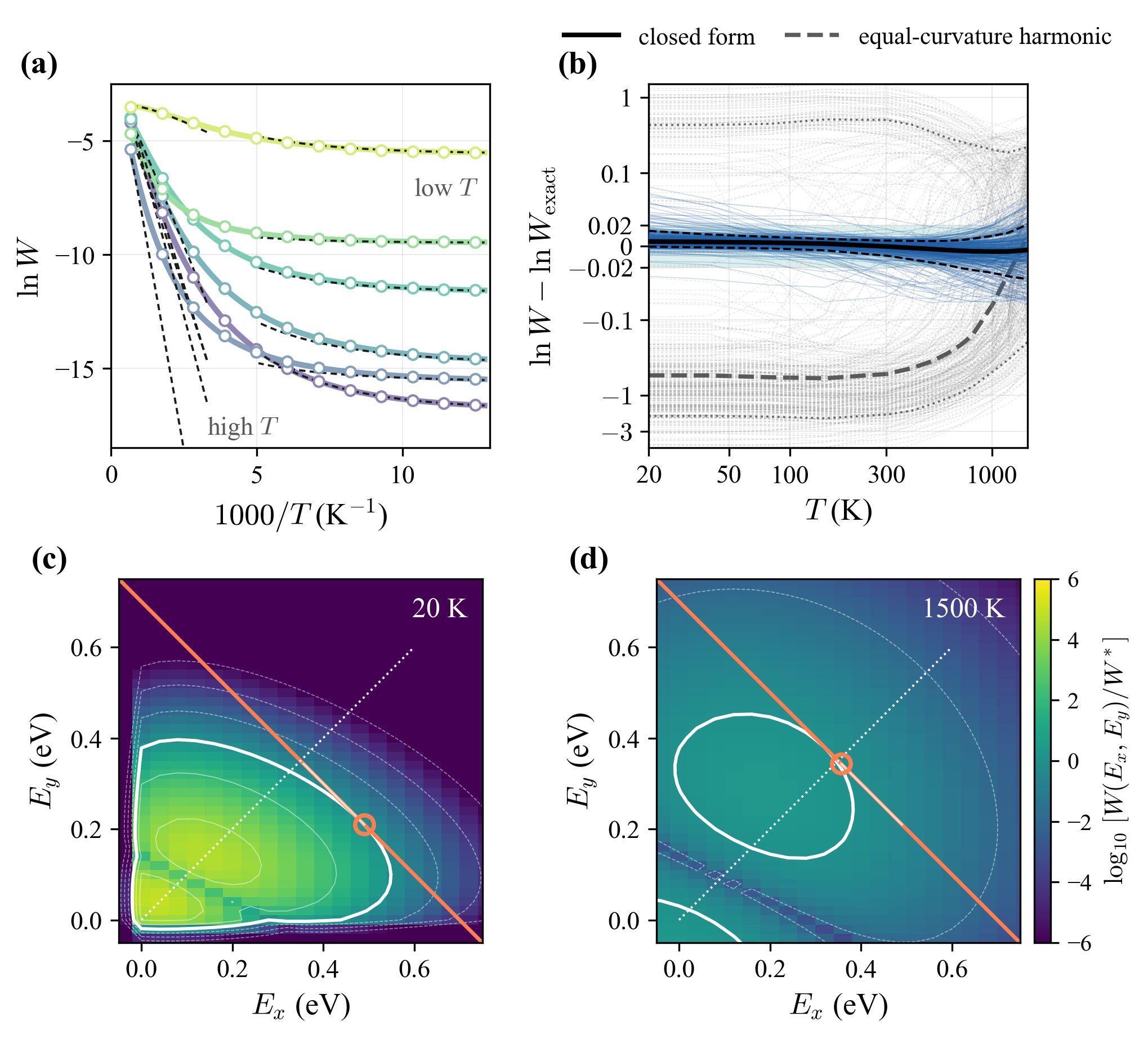}
        \caption{(a) Temperature limits of Eq.~\eqref{eq:lnWD} (dashed); and exact rates (\ref{eq:multidim-cp}) (circles) on five random surfaces and the \textit{reference surface} for (c-d) with $\hbar\omega_{x,y}=40,20$~meV, $E_{r,d}=0.09$~eV, $E_t=0.70$~eV; (b) deviation from exact $\ln(W)$ on $362$ surfaces from $20$ to $1500$~K for general form (black) and Eq.~\eqref{eq:lnWD} (gray); (c-d)  $W(E_x,E_y)/W^\ast$ from (Eq.~\ref{eq:partition-sum}) at $20$ and $1500$~K on the reference surface, with optimal partitions (circle) and $E_x+E_y=E_t$ (orange). Parameters sample from $\hbar\omega_y\in \{20, 25, 30\}$~meV, $\omega_x/\omega_y\in\{1, 2, 3\}$, $E_{r,d}\in[0.04,0.20]$~eV with equal curvature in (a), and $\hbar\omega_i\in[22,38]$~meV, $\omega_f/\omega_i\in[0.85,1.17]$, otherwise as in Fig.~\ref{fig:lowT-parity}, in (b).}
        \label{fig:low-temp}
    \end{figure}
    \begin{align}
     W_{\rm sp}^d=e^{-S_d(2\bar n_d+1)} \bigl(\tfrac{\bar n_d+1}{\bar n_d}\bigr)^{p/2} I_p\bigl(2S_d\sqrt{\bar n_d(\bar n_d+1)}\bigr),
      \label{eq:bessel}
    \end{align}
    with $\bar n_d \equiv (e^{\hbar\omega_d/\tau}-1)^{-1}$. Debye expansion of the Bessel term $I_p(\cdot)$ gives $\psi_d\equiv\ln W_{\rm sp}^d + \frac{1}{2} \ln(2 \pi \sigma_d)$, the finite-temperature analogue of the emission probability \eqref{eq:gD},
    \begin{align}
      \psi_d(p,\tau)\!=\!-S_d(2\bar n_d{+}1) \!+\!\frac{\,\hbar\omega_d p}{2\tau}
      +\sigma_d-p\,\mathrm{sinh}^{-1}\frac{p}{z_d},
      \label{eq:psi-d}
    \end{align}
    with $\sigma_d=\sqrt{p^2+z_d^2}$ and $z_d=S_d/\sinh(\hbar\omega_d/2\tau)$. As at $T=0$, the convolution is dominated by the partition that maximizes $\sum_d\psi_d$ at fixed $\sum_dE_d=E_t$, which requires $\partial\psi_d/\partial E_d=-\lambda$ for Lagrange multiplier $\lambda$, forcing the energy partition $E_d(\tau)=E_{r,d} \cdot \sinh[\hbar\omega_d(\tfrac{1}{2\tau}+\lambda)]/{\sinh(\hbar\omega_d/2\tau)}$. Finally, Gaussian fluctuations about this partition give
    \begin{align}
      \ln W_D(\tau)\!\approx\!\sum_d\psi_d(E_d)
      \!-\! \tfrac{1}{2} \ln\left(2\pi\sum_d(\hbar\omega_d)^2\sigma_d\right) \!+\!\ln\langle L^2 \rangle.
      \label{eq:lnWD}
    \end{align}
    Comparing Eq.~\eqref{eq:lnWD} for finite-$T$ to Eq.~\eqref{eq:contD} for $T = 0$, $\psi_d$ resembles the emission probability, and $(\hbar\omega_d)^2\sigma_d$ replaces the variance of released energy, $\hbar\omega_dE_d$. Evaluating mid-temperature rates from the parameters $(E_t,E_{r,d},\hbar\omega_d,g_d)_{d = 1}^{D}$ requires only the root $\lambda(\tau)$.

    At low-$T$, Eq.~\eqref{eq:lnWD} reduces to our low-temperature form Eq.~\eqref{eq:contD}; as $T \to \infty$, $\psi_d\to-(E_d-E_{r,d})^2/4E_{r,d}\tau$, and Eq.~\eqref{eq:lnWD} reduces to our high-temperature form \eqref{eq:EB-marcus} (End Matter). Between these limits, each mode transitions from quantum to classical when $z_d\approx p$, or $\sinh(\hbar\omega_d/2k_BT)\approx E_{r,d}/E_d$; hence, vibrational modes accepting the most energy beyond relaxation remain quantum to the highest temperatures. For $D=2$, this transition appears in the joint line shape $W(E_x,E_y)$, the summand of Eq.~\eqref{eq:partition-sum}, which broadens from a narrow quantum peak at $20$~K to a wide thermal distribution at $1500$~K; the optimal partition, the maximum of $W$ along $E_x+E_y=E_t$, accordingly moves from the stiff mode accepting nearly all excess energy to the classical partition $E_d=E_{r,d}E_t/E_{r,\rm tot}$ (Fig.~\ref{fig:low-temp}(c,d)).

    The mid-temperature interpolant Eq.~\eqref{eq:lnWD} extends naturally to anharmonic modes and unequal curvatures by replacing $\psi_d$ by the Laplace transform $\Phi_d(\lambda)=\ln\left(\sum_{m,n}w_m|S_d(m,n)|^2e^{\lambda\varepsilon_{mn}}\right)$ of  line-shapes for each vibrational mode, with $\varepsilon_{mn} = \varepsilon^{(d)}_{f,n}-\varepsilon^{(d)}_{i,m}$ being the energy released into mode $d$, so that $\ln W\approx\Phi(\lambda)-\lambda E_t-\tfrac12\ln(2\pi\Phi'')+f(K,\Phi)$ at $\Phi'(\lambda)=E_t$, for $\Phi=\sum_d\Phi_d$ and a coupling factor $f(K, \Phi) = \ln\bigl[K-\tfrac{K''}{2\Phi''}+\tfrac{K'\Phi'''}{2\Phi''^2}+K(\tfrac{\Phi''''}{8\Phi''^2}-\tfrac{5\Phi'''^2}{24\Phi''^3})\bigr]$ that generalizes $\ln\langle L^2\rangle$. For harmonic modes with unequal curvature, $\Phi_d$ may be computed in characteristic defect parameters (End Matter). Across $362$ harmonic and anharmonic surfaces between $20$--$1500$~K, this mid-temperature interpolation reproduces exact rates with median deviation below $0.001$ in $\ln(W)$, with $90\%$ of rates within $0.02$ in $\ln(W)$, and Eq.~\eqref{eq:lnWD} reproduces $\ln(W)$ with median deviation $0.004$ on harmonic, equal-curvature surfaces (Fig.~\ref{fig:low-temp}(b)).

 \begin{figure}[t]
  \centering
  \includegraphics[width=\linewidth]{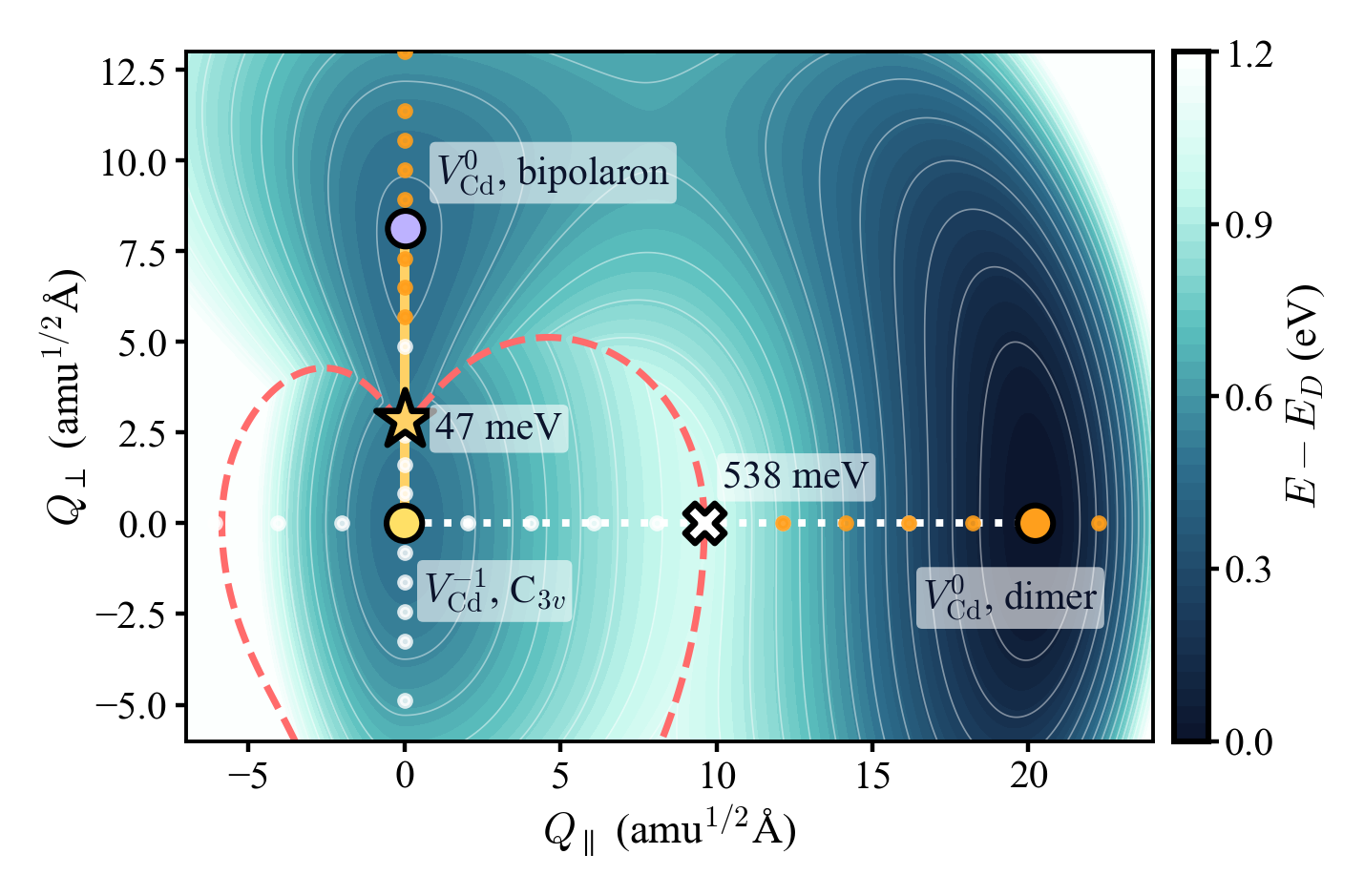}
\caption{CdTe:$V_{\rm Cd}$ on the plane of the straight paths of Ref.~\cite{Kavanagh2021} to the Te dimer ($Q_\parallel$) and the bipolaron ($Q_\perp$). Color gives the lower of the initial ($V_{\rm Cd}^{-1}+h^+$) and final ($V_{\rm Cd}^{0}$) surfaces relative to the dimer, with the crossing curve $S$ (red), minima (large circles) and DFT energies (small points). The straight path (dotted) crosses $S$ at $538$~meV (cross), while $\mathbf Q^\ast$ (star) lies on the bipolaron path (gold) at $47$~meV.}  \label{fig:cdte}
\end{figure}

\vspace{\baselineskip}

   \textit{Application to $\rm{CdTe}:V_{\rm Cd}$.} 
   
   The cadmium vacancy is a dominant acceptor in CdTe photovoltaics, and hole capture by $V_{\rm Cd}^{-1}$ terminates either in the Te-dimer ground state $V_{\rm Cd}^{0}$ or a metastable C$_{2v}$ bipolaron. Ref.~\cite{Kavanagh2021} treats each process as a separate one-dimensional straight-line path under hybrid-functional DFT; since the bipolaron converts thermally to the dimer over a barrier of at most $0.30$~eV, the bipolaron route sets the hole-capture rate sequentially.

We define each capture route by displacements $\Delta\mathbf Q_X= \sqrt{m_a}\,\mathbf u^X_a$, where $\mathbf u^X_a$ denotes the displacement of atom $a$ from the $C_{3v}$ ground-state to the product $X\in\{D,B\}$ (dimer, bipolaron). Projecting both structures onto a shared reference frame, the angle $\theta$ between the two paths satisfies
\begin{equation}
\cos\theta=\frac{\Delta\mathbf Q_D\cdot\Delta\mathbf Q_B}{|\Delta\mathbf Q_D|\,|\Delta\mathbf Q_B|}
=\frac{\sum_a m_a\,\mathbf u^D_a\cdot\mathbf u^B_a}{|\Delta\mathbf Q_D|\,|\Delta\mathbf Q_B|},
\label{eq-angle}
\end{equation}
which gives $\theta=89.7^\circ$ across all $C_{3v}$-symmetries, since the two products relax largely disjoint sets of atoms. Hence, the displacements $\Delta \textbf{Q}_D$, $\Delta \textbf{Q}_B$ define a plane containing all three structures, and we can choose orthogonal coordinates $Q_{\parallel}$ towards the dimer and $Q_{\perp}$ towards the bipolaron (Fig.~\ref{fig:cdte}). The DFT energies from Ref.~\cite{Kavanagh2021} along each path then lie on the axes of this plane; we interpolate the surfaces between them (Supplemental Material~\cite{SM}).

On the $(Q_{\perp}, Q_{\parallel})$-plane, accepting vibrational modes are soft, with $\hbar\omega/k_BT\lesssim0.6$ at $300$~K, so capture follows the high-temperature form of Eq.~\eqref{eq:EB-marcus}, with the barrier set by the minimum-crossing point $\textbf{Q}^*$. The straight path to the ground state crosses at $0.538$~eV, while $\mathbf Q^\ast$ lies on the path connecting the $C_{3v}$-minimum to the bipolaron at $47$~meV, a reduction of $0.49$~eV (Fig.~\ref{fig:cdte}). At $300$~K, this reduction raises the rate by $e^{\Delta E_B/k_BT}=1.8\cdot10^{8}$, partly offset by the coupling $\mathbf g\cdot(\mathbf Q^\ast-\mathbf Q_0)$ at $\mathbf Q^\ast$, so that the rate exceeds that of the straight path by $2.4\cdot10^{7}$, and by over $10^{5}$ throughout $100$--$400$~K; Eq.~\eqref{eq:multidim-cp} reproduces these estimates to within $7\%$ throughout $100$--$400$~K (Supplemental Material~\cite{SM}). Thus, capture through the metastable bipolaron, previously treated as a separate channel, appears as the $Q_{\perp}$ component of the minimum $\textbf{Q}^*$ along the multidimensional surface $S$, with barrier $E_B^{2D}$ setting the capture rate.

\vspace{\baselineskip}

   \textit{Conclusion.} 
   
   We have identified high- and low-temperature asymptotics Eq.~\eqref{eq:EB-marcus} and Eq.~\eqref{eq:contD} for carrier capture rates at defects that apply irrespective of anharmonicity, mode-coupling, and multidimensionality and hold across transitions obeying Fermi's golden rule. Our example, CdTe:$V_{\rm Cd}$, illustrates that multidimensionality strongly modifies capture rates. Future experimental capture measurements yielding Arrhenius barriers well below $(E_t-E_r)^2/4E_r$ would confirm this~\cite{Lang1974}.  A particularly exciting result is Eq.~\eqref{eq:lnWD}, which accurately interpolates between these limits for a wide range of potential energy surfaces. Hence, knowledge of only a few parameters $(E_B, E_t,E_{r,d},\hbar\omega_d,g_d)$ characterizing a defect enables prediction of capture rates at any temperature through Eq.~\eqref{eq:lnWD} and its anharmonic, unequal-curvature extension. Most of these parameters are attainable from DFT calculations, while $g_d$ can be calculated with the approach described in Ref.~\cite{turiansky2021nonrad}. For a general defect, obtaining the classical barrier $E_B$, set by the minimum-crossing point $\mathbf Q^\ast$, is more challenging.  Given diabatic surfaces, $\mathbf Q^\ast$ and $E_B$ follow from a constrained minimization, but standard DFT gives adiabatic rather than diabatic surfaces, requiring extrapolation of the surfaces to $\textbf{Q}^*$. Approaches to accurately and efficiently calculate $E_B$ would be a rewarding topic for future research.

\begin{acknowledgments}
Sandia National Laboratories is a multimission laboratory managed and operated by National Technology and Engineering Solutions of Sandia, LLC, a wholly owned subsidiary of Honeywell International Inc., for the U.S. Department of Energy's National Nuclear Security Administration under contract DE-NA0003525. SAND\#0000-XXXXX.

This paper describes objective technical results and analysis. Any subjective views or opinions that might be expressed in the paper do not necessarily represent the views of the U.S. Department of Energy or the United States Government.
\end{acknowledgments}

\textit{Data availability.} The data that support the findings of this article cannot be made publicly available because their release requires review and approval under Sandia National Laboratories' information-release policy; such data will be made publicly available upon completion of internal review.

\bibliography{apssamp}

\appendix

\vspace{\baselineskip}

\begin{center}
    \textbf{End Matter}
\end{center}

We present details of derivation for both the multidimensional low-temperature form \eqref{eq:contD} and the finite-temperature line-shape \eqref{eq:lnWD}. We then discuss an explicit form of the mid-temperature interpolant in the unequal-curvature case. Further, in Table~\ref{tab:symbols}, we present a summary of the symbols that we adopt in our calculations. 

\textit{Multidimensional low-temperature rate.} We obtain Eq.~\eqref{eq:contD} from the ground-state sum \eqref{eq:exactD} in three step: transforming the sum over partitions into an integral over energies $E_d$ into each mode; expanding the integrand about the optimal split; and averaging $L^2$ over the resulting Gaussian. First, to obtain (\ref{eq:gD}), we approximate the emission probability per mode by $\ln(e^{-S_d}S_d^{n_d}/n_d!)\simeq\mathcal G_d(E_d)-\tfrac12\ln(2\pi n_d)$, where $\mathcal G_d(E_d)=[E_d-E_{r,d}-E_d\ln(E_d/E_{r,d})]/\hbar\omega_d$ is the summand of \eqref{eq:gD}. Replacing each sum over $n_d$ by an integral over $dE_d/\hbar\omega_d$ under the $\delta$-function of Eq.~\eqref{eq:multidim-cp},
\begin{align}
  W_0^{(D)}\simeq\int\prod_d\frac{dE_d\,e^{\mathcal G_d(E_d)}}{\sqrt{2\pi\hbar\omega_dE_d}}\;
  \delta\Bigl(\textstyle\sum_dE_d-E_t\Bigr)\,L^2 .
  \label{eq:em-W0}
\end{align}
The integrand is maximized at the optimal division $\{E_d^*\}$; maximizing $\sum_d\mathcal G_d(E_d)$ at fixed $\sum_dE_d=E_t$ requires $\ln(E_d/E_{r,d})/\hbar\omega_d=\lambda$ for every $d$, so that
$E_d=E_{r,d}e^{\hbar\omega_d\lambda}$, and the exponent takes the value $\mathcal G(\{E_d^\ast\})$ in Eq.~\eqref{eq:contD}. About this point $\partial^2_{E_d}\mathcal G_d(E_d)=-\eta_d$; writing the perturbation $E_d=E_d^\ast+\varepsilon_d$, the integrand becomes a Gaussian in fluctuations $\varepsilon_d$, weighted $\eta_d$ and restricted to partitions that conserve $E_t$, $\sum_d\varepsilon_d=0$, whose integral is
\begin{align}
  \int\prod_d d\varepsilon_d\,\delta\Bigl(\textstyle\sum_d\varepsilon_d\Bigr)\,
  e^{-\frac12\sum_d\eta_d\varepsilon_d^2}=\sqrt{\Theta_D},
  \label{eq:em-gauss}
\end{align}
for $\Theta_D=(2\pi)^{D-1}/e_{D-1}(\eta)$, with $\eta_d=1/\hbar\omega_dE_d$ and $e_{D-1}(\eta)=(\prod_d\eta_d)\sum_d\eta_d^{-1}$ the $(D - 1)$-th elementary symmetric polynomial. Aggregating the Stirling contributions, $\tfrac12\ln\Theta_D-\tfrac12\sum_d\ln(2\pi\hbar\omega_dE_d)=-\tfrac12\ln(2\pi\sum_d\hbar\omega_dE_d)$, we obtain the form of Eq.~\eqref{eq:contD}. Further, $L$ is linear in each energy $E_d$, with slope $a_d=g_d/(2\hbar\omega_d\sqrt{\alpha E_{r,d}})$ in mode $d$, so its average over Gaussian fluctuations $\eps_d$, with variance $\eta_d^{-1}$ and satisfying $\sum_d \eps_d = 0$, is $(L^\ast)^2+\mathrm{Var}(L)$ as in Eq.~(\ref{eq:contD}).

\textit{Two-dimensional formula.} For $D=2$, we provide an explicit low-temperature form. Write $E_x=(1-\eps)E_t$ and $E_y=\eps E_t$, with $x$ the stiffer mode, such that $\hbar\omega_x\ge\hbar\omega_y$. The optimal partition satisfies $\ln(E_d/E_{r,d})/\hbar\omega_d=\lambda$, so $\lambda=\ln[(1-\eps)E_t/E_{r,x}]/\hbar\omega_x$ and substituting for $E_y$ gives
\begin{align}
  \eps=\frac{E_{r,y}}{E_t}\left[\frac{(1-\eps)E_t}{E_{r,x}}\right]^{\hbar\omega_y/\hbar\omega_x}.
  \label{eq:em-eps}
\end{align}
The left-hand side increases from $0$ to $1$ on $\eps\in[0,1]$, while the right-hand side decreases from its value at $\eps = 0$ to $0$ at $\eps = 1$, so Eq.~\eqref{eq:em-eps} has exactly one root. Eliminating $\lambda$ from $\mathcal G(\{E_d^\ast\})$ in the same manner,
and writing $L^\ast=\sum_da_d(E_d-E_{r,d})$, Eq.~\eqref{eq:contD} becomes
\begin{align}
  \ln W_0^{(2)}\approx{}&\frac{(1-\eps)E_t-E_{r,x}}{\hbar\omega_x}+\frac{\eps E_t-E_{r,y}}{\hbar\omega_y}\nonumber\\
  &-\frac{E_t}{\hbar\omega_x}\ln\frac{(1-\eps)E_t}{E_{r,x}}\nonumber\\
  &-\tfrac12\ln\bigl\{2\pi E_t\bigl[(1-\eps)\hbar\omega_x+\eps\hbar\omega_y\bigr]\bigr\}\nonumber\\
  &+\ln\Bigl\{\bigl[a_x((1{-}\eps)E_t-E_{r,x})+a_y(\eps E_t-E_{r,y})\bigr]^2\nonumber\\
  &+\frac{(a_x-a_y)^2\,\eps(1-\eps)E_t}{(1-\eps)/\hbar\omega_y+\eps/\hbar\omega_x}\Bigr\},
  \label{eq:em-2d}
\end{align}
which is explicit in $(E_t,E_{r,d},\hbar\omega_d,g_d)$. The first two lines constitute $\mathcal G(\{E_d^\ast\})$; the third line gives the variance of released energy; and the last two lines describe local fluctuations $(L^\ast)^2$ and $\mathrm{Var}(L)$. For $\hbar\omega_x=\hbar\omega_y$, the first two lines of (\ref{eq:em-2d}) reduce to the one-dimensional form of Eq.~\eqref{eq:gap-law} with $E_r=E_{r,\rm tot}$.

\textit{Finite-temperature line shape.} The form of Eq.~\eqref{eq:lnWD} follows the derivation in the main text, with the factor $(2\pi\sigma_d)^{-1/2}$ replacing the Stirling contribution; here, we derive the partition $E_d(\tau)$ and the two limits. Since $\partial_p[\sigma_d-p\sinh^{-1}(p/z_d)]=-\sinh^{-1}(p/z_d)$, Eq.~\eqref{eq:psi-d} gives
\begin{align}
  E_d(\tau)=E_{r,d}\,\frac{\sinh[\hbar\omega_d(\tfrac{1}{2\tau}+\lambda)]}{\sinh(\hbar\omega_d/2\tau)},
  \qquad \sum_dE_d(\tau)=E_t ,
  \label{eq:em-Ed}
\end{align}
with the left-hand sum increasing monotonically in $\lambda$, so that $\lambda(\tau)$ is a single root for any $D$.  Eq.~\eqref{eq:em-Ed} thus partitions $E_t$ among $D$ modes; expanding about this partition, with $\eta_d=[(\hbar\omega_d)^2\sigma_d]^{-1}$, gives Eq.~\eqref{eq:lnWD}.

At low temperature, we analyze each term in the expression for $\psi_d$ in Eq.~(\ref{eq:psi-d}). We have $z_d\simeq2S_de^{-\hbar\omega_d/2\tau}\ll p$, so the ratio in Eq.~\eqref{eq:em-Ed} tends to $e^{\hbar\omega_d\lambda}$, giving $E_d=E_{r,d}e^{\hbar\omega_d\lambda}$; with $\sinh^{-1}(p/z_d)\to\ln(p/S_d)+\hbar\omega_d/2\tau$ canceling the linear term of Eq.~\eqref{eq:psi-d} and $\sigma_d\to p$, we have $\psi_d\to\mathcal G_d(E_d)$ by (\ref{eq:psi-d}). Hence, Eq.~\eqref{eq:lnWD} reduces to Eq.~\eqref{eq:contD} in the low-temperature limit. Low-temperature dependence arises from thermal population of each mode, which scales as $e^{-\hbar\omega_d/\tau}$:
\begin{align}
  \ln W_D(\tau)-\ln W_0^{(D)}\approx\sum_d \frac{(E_d-E_{r,d})^2}{\hbar\omega_dE_d} \cdot e^{-\hbar\omega_d/\tau},
  \label{eq:em-rise}
\end{align}
providing a thermal contribution set by the phonon energy $\hbar \omega_d$ and weighted by the energy accepted beyond relaxation, $(E_d - E_{r,d})$; thus, the softest modes dominate low-temperature behavior to leading order.

\begin{table}[!b]
\footnotesize
\setlength{\tabcolsep}{3pt}
\caption{\label{tab:symbols}Crucial symbols and units.}
\begin{tabular}{@{}lll@{}}
\hline
Symbol & Interpretation & Units \\ \hline
$C_p$ & capture coefficient & cm$^3$\,s$^{-1}$ \\
$w_m$, $w_{\mathbf m}$ & thermal occupations & -- \\
$W_{if}$, $g_d$ & electron-phonon couplings & eV\,amu$^{-1/2}$\AA$^{-1}$ \\
$g$, $V$ & degeneracy; supercell volume & --; \AA$^3$ \\
$W(T)$ & vibrational line shape & amu\,\AA$^2$\,eV$^{-1}$ \\
$Q_d$, $Q_{0d}$ & mode coordinate; displacement & amu$^{1/2}$\AA \\
$E_t$ & trap energy & eV \\
$\hbar\omega_{id}$, $\hbar\omega_{fd}$ & initial, final phonon energies & meV \\
$\kappa_{jd}$ & anharmonic coefficients & eV\,(amu$^{1/2}$\AA)$^{-j}$ \\
$O_{m,n}$, $O_d$ & active overlaps & amu$^{1/2}$\AA \\
$R$, $S_d(m,n)$ & basis, spectator overlaps & -- \\
$E_{r,d}$ & reorganization energy & eV \\
$\mathcal O_{\mathbf m,\mathbf n}$ & multimode matrix element & eV \\
$E_B$ & energy barrier & eV \\
$\mathbf Q^\ast$ & minimum-crossing point & amu$^{1/2}$\AA \\
$S_d$ & Huang-Rhys factor & -- \\
$E_d$ & energy into mode $d$ & eV; -- \\
$b_d$, $L$ & displacement factor; $\sum_d g_db_d$ & amu$^{1/2}$\AA; eV \\
$\mathcal G$, $\lambda$ & emission exponent; multiplier & --; eV$^{-1}$ \\
$\tau$, $\bar n_d$, $p$ & $k_BT$; occupation; net quanta & eV; --; -- \\
\hline
\end{tabular}
\end{table}

At high temperature, $s_d\equiv\hbar\omega_d/2\tau\ll1$, so that $2\bar n_d+1=\coth s_d$ and $z_d=S_d/\sinh (s_d) \gg p$. To second order in $p/z_d$, $\sigma_d-p\sinh^{-1}(p/z_d)\simeq z_d-p^2/2z_d$, and Eq.~\eqref{eq:psi-d} becomes
\begin{align}
    \psi_d\simeq-S_d\tanh\left(\frac{s_d}{2}\right)+ps_d-p^2 \frac{\sinh(s_d)}{2S_d} \simeq \frac{-s_d (p-S_d)^2}{2S_d};
\end{align} 
hence, $\psi_d$ approaches $-(E_{d} - E_{r,d})^2/(4 E_{r,d} \tau)$. The ratio in Eq.~\eqref{eq:em-Ed} approaches $1+2\lambda\tau$, so the energy partition becomes $E_d=E_{r,d}E_t/E_{r,\rm tot}$ and $\sum_d\psi_d\to-E_B/\tau$ with $E_B=(E_t-E_{r,\rm tot})^2/4E_{r,\rm tot}$. Since $\sum_d(\hbar\omega_d)^2\sigma_d\to2E_{r,\rm tot}\tau$ gives the prefactor $(4\pi E_{r,\rm tot}\tau)^{-1/2}$, Eq.~(\ref{eq:lnWD}) reduces to the Henry-Lang form \eqref{eq:EB-marcus} at high-temperature. In this limit, $b_d=Q_d^\ast-Q_{0d}$, so that $L^\ast=\mathbf g\cdot(\mathbf Q^\ast-\mathbf Q_0)$ is the coupling at the minimum crossing point $\textbf{Q}^*$, and $\mathrm{Var}(L)$, which grows with
$\tau$, is the thermal deviation of $\mathbf g\cdot(\mathbf Q-\mathbf Q_0)$ along the crossing curve $S$ of the initial and final potential energy surfaces.

We also present the explicit mid-temperature interpolant in the unequal-curvature case. We write
\begin{align}
    \ln W (\tau) \simeq \Phi(\lambda)-\lambda E_t-\tfrac12\ln(2\pi\Phi'')+f(K,\Phi)
\label{eq:em-1}
\end{align}
where $\Phi_d(\lambda) = \ln\left(\sum_{m,n}w_m|S_d(m,n)|^2e^{\lambda\varepsilon_{mn}}\right)$ and $\Phi = \sum_{d} \Phi_d$, as in the main text. Defining $\rho_d=\omega_{id}/\omega_{fd}$, $S_d=E_{r,d}/\hbar\omega_{fd}$, $x_d=(\tau^{-1}+\lambda)\hbar\omega_{id}$ and $y_d=\lambda\hbar\omega_{fd}$, with $t_{id}=\tanh(x_d/2)$, $t_{fd}=\tanh(y_d/2)$, $u_d=\rho_dt_{id}-t_{fd}$ and $v_d=t_{id}-\rho_dt_{fd}$, we obtain the closed form
\begin{align}
  \Phi_d=&\frac{2S_d\rho_d\,t_{id}t_{fd}}{u_d}+\ln\Bigl(2\sinh\frac{\hbar\omega_{id}}{2\tau}\Bigr)\nonumber\\
  &-\frac12\ln\frac{u_dv_d\sinh x_d\sinh y_d}{\rho_d\,t_{id}t_{fd}}.
  \label{eq:uc-closed}
\end{align}
Moreover, we set $K=(\sum_dg_d c_d)^2+\sum_dg_d^2(\nu_d-c_d^2)$ within $f(K, \Phi)$, where $c_d=\sqrt{E_{r,d}/\alpha}\,t_{fd}/\hbar\omega_{fd}u_d$ and $\nu_d= c_d^2 + (u_d^{-1}+t_{id}t_{fd}v_d^{-1})/4\alpha\hbar\omega_{fd}$. Eqs. (\ref{eq:em-1}--\ref{eq:uc-closed}) thereby yield $\ln(W(\tau))$ in closed form. For equal curvatures ($\rho_d=\omega_{id}/\omega_{fd} = 1$), Eq.~\eqref{eq:uc-closed} is the logarithm of the Laplace transform of the line-shape $W_{\rm sp}^d$ in Eq.~\eqref{eq:bessel}, and reproduces the mid-temperature interpolant for equal curvature, Eq.~\eqref{eq:lnWD}, with $c_d=b_d$.

\clearpage
\onecolumngrid
\makeatletter
\@removefromreset{equation}{section}
\def\@hangfrom@section#1#2#3{\@hangfrom{#1#2}#3}
\let\@sectioncntformat\@seccntformat
\makeatother
\setcounter{secnumdepth}{2}
{0}\setcounter{figure}{0}\setcounter{table}{0}\setcounter{section}{0}
\renewcommand{\theequation}{S\arabic{equation}}
\renewcommand{\thefigure}{S\arabic{figure}}
\renewcommand{\thetable}{S\arabic{table}}
\renewcommand{\thesection}{S\arabic{section}}
\setcounter{secnumdepth}{2}
\newcommand{\meq}[1]{Eq.~(#1) of the main text}
\begin{center}
{\large\textbf{Supplemental Material}}
\end{center}
\vspace{1em}

This Supplementary Material includes further specification regarding our numerical methods and convergence dynamics  (Sec.~\ref{sec:methods}), the reference forms against which we evaluate our closed forms (Sec.~\ref{sec:exact}), and convergence of high-temperature barrier correspondence results  (Sec.~\ref{sec:highT}). We also present brief alternative derivations of low- and finite-temperature expressions that corroborate our asymptotic forms (Sec.~\ref{sec:lowT}), and provide clarity on parameters invoked in the CdTe:$V_{\rm Cd}$ calculation (Sec.~\ref{sec:cdte}).

\section{Numerical methods and convergence}\label{sec:methods}

We first describe the evaluation of the capture coefficient $C_p$ in multidimensional and anharmonic settings, which proceeds through Eqs.~(5)--(8) of the main text. The capture coefficient $C_p$ and overlap elements $\mathcal{O}_{\textbf{m}, \textbf{n}}$ are computed as follows:
\begin{align}
\label{sm-textref1}
    C_p &= \frac{2\pi g V}{\hbar} \sum_{\mathbf{m}} w_{\mathbf{m}}
      \sum_{\mathbf{n}} \big| \mathcal{O}_{\mathbf{m},\mathbf{n}} \big|^2\,
      \delta\!\left( E_{i,\mathbf{m}} - E_{f,\mathbf{n}} \right), \\
    \label{sm-textref2}
       \mathcal{O}_{\mathbf{m},\mathbf{n}} &= \sum_d \left[ g_d\, O_d(m_d,n_d)
  \prod_{d'\neq d} S_{d'}(m_{d'},n_{d'}) \right]
\end{align}
where we recall that $O_d(m_d, n_d) = \langle \chi^{(d)}_{i,m_d} | Q_d - Q_{0d} | \chi^{(d)}_{f,n_d} \rangle$ includes the $Q_d - Q_{0d}$ displacement, whereas $S_d(m_d, n_d) = \langle \chi^{(d)}_{i,m_d} | \chi^{(d)}_{f,n_d} \rangle$ does not.

The size of the basis is determined from the classical two-dimensional barrier and a sufficiently high threshold, $N_d=\lfloor(E_B^{\rm 2D}+8k_BT_{\max})/\hbar\omega_{id}\rfloor+\lfloor E_t/\hbar\omega_{fd}\rfloor+10$, such that all of thermally populated initial energy levels and every possible final level (which satisfies the constraints of energy conservation) lie well within the basis. We ensure the fitted barriers are converged to within $0.1$~meV in basis size and the window on which the spline is applied. This method compromises accuracy in fits above $T = 3000 \, \text{K}$ due to numerical instability in the interpolants; the approach of Sec.~\ref{sec:exact}, which is free of interpolation, is more stable for such regimes.

Convergence difficulties abound in determining the line shapes for $W(T)$ and $C_p(T)$. First, calculation of rates through Eq.~(\ref{sm-textref1}) at the final energy level requires a sum over vibrational energy levels of overlaps that alternate in sign; such behavior requires the interpolation to act on squared quantities. Second, thermal populations at high temperature reach levels whose number grows as $k_BT/\hbar\omega$, while overlaps under unequal curvature are computed through recursions in high-precision arithmetic whose cost grows superlinearly in basis size. Therefore, double precision cross-basis overlaps become unstable beyond $350$ levels, compromising the temperature range of the rates; this issue is addressed, however, by the method of Sec.~\ref{sec:exact}. Third, the rates $C_p$ themselves span numerous orders of magnitude across PES and temperatures; therefore, we assess agreement in $\ln(W)$ and fitted barriers at the level of meV. Finally, evaluating the line shape through a Gaussian about the stationary point remains accurate at all temperatures only when the coupling enters as a slowly varying prefactor, as in Eqs.~(14) and (18) of the text; if the coupling is instead included in the exponent, the Gaussian term is erroneous by as much as $0.25$ in $\ln(W)$ at $1500$~K (Sec.~\ref{sec:exact}). To address these difficulties, we can either compare against surfaces whose frequencies are integer multiples of one another or evaluate the rate using the imaginary-time approach of Sec.~\ref{sec:exact}.

\section{Exact references}\label{sec:exact}

Testing the closed forms of the main text requires rates that are exact to well below their expected deviations of $10^{-3}$ to $10^{-2}$ in $\ln(W)$, whereas evaluation of Eq.~(\ref{sm-textref1}) through interpolation of the matrix element between final energy levels may well accumulate inaccuracies, as mentioned above. We obtain such references by either using surfaces whose frequencies are integer multiples of one another, which we denote as \textit{commensurate} surfaces, or, preferably, by decomposing the rate as a Fourier integral over imaginary time. Both such methods eliminate the need for interpolation.

For a specific class of surfaces, we have that the frequencies under anisotropy are commensurate, in the sense that $\hbar\omega_x=k\,\hbar\omega_y$ for some integer $k$. In this case, the trap energy $E_t$ is a multiple of $\hbar\omega_y$, and therefore energy conservation selects discrete final levels such that the double sum of Eq.~(\ref{sm-textref1}) does not require interpolation. Additionally, for equal initial and final curvatures, the overlap element $O_d(m_d, n_d)$ is a fixed multiple of the Franck-Condon overlap, namely $O_d(m,m+p)=-b_d(p)\,S_d(m,m+p)$ with $b_d(p)=(p\hbar\omega_d-E_{r,d})/(2\hbar\omega_d\sqrt{\alpha E_{r,d}})$, since $V_f-V_i$ is linear in $Q_d-Q_{0d}$. The sum over initial levels of each mode then collapses to the Huang-Rhys line-shape (16) from the main text; the sum for $D = 2$ collapses into a single sum over the net quanta $p_x$ released by mode $x$, with the corresponding quanta $p_y=(E_t-\hbar\omega_xp_x)/\hbar\omega_y$. This collapsed sum agrees with the direct double sum to within $3\times10^{-4}$ in $\ln W$; it omits only the partitions in which net absorption proceeds entirely into a single mode, which contribute $0.004$ in $\ln(W)$ at $1000$~K and $0.012$ at $1500$~K on the most affected surface. We therefore utilize this calculation as the exact reference for such surfaces below $1500$~K.

Alternatively, an approach that does not require commensurate frequencies nor interpolation follows directly from the structure of Eqs.~(\ref{sm-textref1}-\ref{sm-textref2}). Specifically, a transition from initial state $(m_x, m_y)$ to $(n_x, n_y)$ releases energy $\varepsilon_x+\varepsilon_y$, with $\varepsilon_{mn}=E_{f,n}-E_{i,m}$ being the energy released by mode $d$ in going from initial level $m$ to final level $n$, and the $\delta$-function selects $\varepsilon_x+\varepsilon_y=E_t$. The line shape is therefore the double sum \[W=\sum_{m_x,n_x}\sum_{m_y,n_y}w_{m_x}w_{m_y}\,\bigl|g_xO_x(m_x,n_x)S_y(m_y,n_y)+g_yS_x(m_x,n_x)O_y(m_y,n_y)\bigr|^2\,\delta\bigl(E_t-\varepsilon_{m_xn_x}-\varepsilon_{m_yn_y}\bigr),\] in which energy conservation is the only condition that generates coupling between the two modes.

We can then expand the $\delta$-function as a Fourier integral, $\delta(E_t-\varepsilon_x-\varepsilon_y)= \frac{1}{2\pi} \cdot \int dt\,e^{itE_t}e^{-it\varepsilon_x}e^{-it\varepsilon_y}$, and therefore rewriting the overlap contribution gives $W$ in a form such that each term separates into a contribution from $(m_x,n_x)$ and $(m_y,n_y)$:
\begin{align}
  W&=\frac{1}{2\pi}\int dt\;e^{itE_t}\sum_{m_x,n_x}\sum_{m_y,n_y}w_{m_x}w_{m_y}
     \Bigl[g_x^2O_x^2S_y^2+g_y^2S_x^2O_y^2+2g_xg_y\,O_xS_x\,O_yS_y\Bigr]e^{-it\varepsilon_{m_xn_x}}e^{-it\varepsilon_{m_yn_y}}\\
   &=\! \frac{1}{2\pi}\int dt\;e^{itE_t}\Biggl[\,
     g_x^2\Bigl(\sum_{m_x,n_x}w_{m_x}O_x^2e^{-it\varepsilon_{m_xn_x}}\Bigr)\Bigl(\sum_{m_y,n_y}w_{m_y}S_y^2e^{-it\varepsilon_{m_yn_y}}\Bigr)
    \!+\! g_y^2\Bigl(\sum_{m_x,n_x}w_{m_x}S_x^2e^{-it\varepsilon_{m_xn_x}}\Bigr)\Bigl(\sum_{m_y,n_y}w_{m_y}O_y^2e^{-it\varepsilon_{m_yn_y}}\Bigr)\\
   &\qquad\qquad\qquad\;+\,2g_xg_y\Bigl(\sum_{m_x,n_x}w_{m_x}O_xS_x\,e^{-it\varepsilon_{m_xn_x}}\Bigr)\Bigl(\sum_{m_y,n_y}w_{m_y}O_yS_y\,e^{-it\varepsilon_{m_yn_y}}\Bigr)\Biggr]\\
   \label{eq:last-supp}
   &\equiv \frac{1}{2\pi}\int dt\; \exp(it E_t) \cdot \Bigl[g_x^2\,\widetilde W^x_{\rm act} (\lambda) \widetilde W^y_{\rm sp} (\lambda) +g_y^2\,\widetilde W^x_{\rm sp} (\lambda) \widetilde W^y_{\rm act} (\lambda) +2g_xg_y\,\widetilde W^x_{\rm c} (\lambda) \widetilde W^y_{\rm c} (\lambda) \Bigr]_{\lambda=it},
\end{align}
where, for each mode $d$, we evaluate the Fourier transforms of the spectator, active and cross line shapes in parameter $\lambda$ as
\begin{equation}
  \widetilde W^d_{\rm sp}(\lambda)=\sum_{m,n}w_m\,S_d^2\,e^{-\lambda\varepsilon_{mn}},\qquad
  \widetilde W^d_{\rm act}(\lambda)=\sum_{m,n}w_m\,O_d^2\,e^{-\lambda\varepsilon_{mn}},\qquad
  \widetilde W^d_{\rm c}(\lambda)=\sum_{m,n}w_m\,O_dS_d\,e^{-\lambda\varepsilon_{mn}},
  \label{eq:Wtilde}
\end{equation}
and therefore each contribution involves summation over the transitions within a single mode, weighted by thermal contributions $w_m$. Therefore, setting the term in brackets to be $Y(\lambda)=g_x^2\,\widetilde W^x_{\rm act}\widetilde W^y_{\rm sp}+g_y^2\,\widetilde W^x_{\rm sp}\widetilde W^y_{\rm act}+2g_xg_y\,\widetilde W^x_{\rm c}\widetilde W^y_{\rm c}$, the rate itself is given by the corresponding integral in (\ref{eq:last-supp}) with $\lambda = it$. This contribution $Y(\lambda)$ is the counterpart of the expression in brackets within Eq. (15) of the main text.

In form (\ref{eq:last-supp}),  the integral is fairly delicate, since, for real $t$, the integrand $\exp({itE_t}) \cdot Y(it)$ oscillates rapidly, and the weights $w_mS_d^2$ span many orders of magnitude, and therefore the rate emerges from contributions among transitions that might not necessarily conserve energy until the discretized integration procedure is sufficiently fine. However, since the integrand $e^{zE_t}Y(z)$ is a finite sum of exponentials and hence analytic in $z=\lambda+it$, we may deform the integration contour from the imaginary axis to the parallel line through any real $\lambda$, thereby replacing $it$ with $\lambda + it$ throughout Eq.~(\ref{eq:last-supp}). Consequently, the resulting prefactor $e^{-\lambda\varepsilon}$ suppresses transitions that violate energy conservation, and we can apply the stationary-phase principle to approximate the value of the integral. Specifically, we center the contour at the stationary point of the spectator part alone, $\lambda E_t+\sum_d\ln\widetilde W^d_{\rm sp}$, which carries the exponential dependence on $\lambda$ and remains well-defined where the coupling factors vanish; this yields a stationary point $\lambda^*$ that also plays the role of the Lagrange multiplier $\lambda$ of the main text. Close to this stationary point $\lambda^*$, the integrand assumes maximum modulus, and decays under deviations per a Gaussian form away from $\lambda^*$. Since this method requires continuing $t$ to $t-i\lambda$, we refer to this as the \textit{imaginary-time approach}, and the rate follows as:
\begin{equation}
  W(T) \simeq \frac{1}{2\pi}\int_{-\pi/\hbar\omega_{\max}}^{\pi/\hbar\omega_{\max}}dt\;
  \mathrm{Re}\bigl[e^{(\lambda^\ast+it)E_t}\,\cdot Y(\lambda^\ast+it)\bigr]
  \label{eq:contour}
\end{equation} 
where we integrate over a full period applied on the largest vibrational frequency $\omega_{\text{max}}$ in question. 

About $t=0$, the logarithm of the integrand expands as $\Phi(\lambda^\ast+it)\simeq\Phi(\lambda^\ast)-\tfrac12t^2\sum_dv_d$, with $\Phi(z)=zE_t+\sum_d\ln\widetilde W^d_{\rm sp}(z)$; here $v_d=\partial_\lambda^2\ln\widetilde W^d_{\rm sp}(\lambda^\ast)$ is the variance of the energy released into mode $d$. Since the linear term vanishes at the stationary point, the integrand is therefore a Gaussian in $t$ of width $(\sum_dv_d)^{-1/2}$, multiplied by a coupling that varies slowly. Integrating this Gaussian gives the prefactor $-\tfrac12\ln(2\pi\sum_dv_d)$ of Eqs.~(14) and (18) of the main text, with $v_d=\hbar\omega_dE_d$ at $T=0$ and $v_d=(\hbar\omega_d)^2\sigma_d$ at finite temperature; Eq.~(\ref{eq:contour}), however, evaluates the full integral without the need for this expansion.

If we truncate the integrand to a Gaussian approximation about $t = 0$, the form from the steepest descent in the main text, (Eq.~(18)), results; however, at high-temperature this term deviates by $(b_x+b_y)^2$ which amounts to $0.25$ in $\ln W$ at $1500$~K. Therefore, we rather evaluate Eq.~(\ref{eq:contour}) numerically in this setting. Our states per mode are obtained by diagonalizing initial and final PES in a shared oscillator basis of 600 states, with frequency $\sqrt{\omega_i\omega_f}$, centered at $Q_0/2$. As a verification, on surfaces with equal curvature, Eq.~(\ref{eq:contour}) agrees with the full direct sum in (\ref{sm-textref1}) to $10^{-4}$ in $\ln(W)$ up to $1500$~K, and on the 91 harmonic surfaces of Table~\ref{tab:window} it agrees with the interpolated rates of Sec.~\ref{sec:methods} to within a standard deviation of $0.007$ in $\ln(W)$ over $400$-$1500$~K.

\section{High-temperature barrier calculations}\label{sec:highT}

At high temperature, the quantum rate expands per the Henry-Lang form
\begin{equation}
  \ln\bigl(C_p\sqrt T\bigr)=c-\frac{E_B}{k_BT}+ \mathcal{O}\bigl((k_BT)^{-3}\bigr),
  \label{eq:fitform}
\end{equation}
where the $(k_BT)^{-3}$ term is the leading contribution from the zero-point energy. We note that, under Eq.~(\ref{eq:fitform}), the fitted barriers coincide with their own classical barriers (Table~\ref{tab:window}), as observed in the main text. For the one-dimensional rates, the result is stable to $\sim2$~meV across temperatures from $300$-$1500$~K; adding correction terms of order $-3$ and $-5$ in $(k_B T)$ only slightly improves convergence. Moreover, leaving the exponent free, i.e. fitting $\ln C_p=c-\nu\ln T-E_B/k_BT$ with $\nu$ alongside the barrier, gives $\nu=0.48\pm0.02$ across surfaces, which confirms the relationship $C_p\propto T^{-1/2}$ in our transition-state theory. For the two-dimensional rates, the fitted barriers coincide with classical barriers within a few meV in all temperature ranges; convergence is not accelerated by the addition of higher-order terms, suggesting that behavior is dominated across temperature regimes by the Arrhenius law.

\begin{table}[h]
\caption{Fitted vs classical barriers in meV, with the mean $\pm$ standard deviation over 91 harmonic surfaces, with fit windows ending at $1500$~K. We evaluate $\hbar\omega/k_BT$ at the bottom end of the window for $\hbar\omega=30$~meV.}
\label{tab:window}
\begin{ruledtabular}
\begin{tabular}{lccccc}
 & & \multicolumn{2}{c}{Arrhenius fits (\ref{eq:fitform})} & \multicolumn{2}{c}{with $(k_BT)^{-3}, (k_B T)^{-5}$}\\
window (K) & $\hbar\omega/k_BT$ & 1D & 2D & 1D & 2D\\
\hline
300-1500 & 1.16 & $-3.8\pm3.3$ & $-4.3\pm3.6$ & $+2.3\pm0.3$ & $-0.2\pm6.1$\\
400-1500 & 0.87 & $-0.3\pm1.5$ & $-1.9\pm4.8$ & $+2.8\pm0.6$ & $-0.7\pm8.0$\\
600-1500 & 0.58 & $+1.9\pm0.2$ & $-1.5\pm7.8$ & $+2.6\pm0.9$ & $-2.9\pm11.9$\\
800-1500 & 0.44 & $+2.2\pm0.5$ & $-2.4\pm10.3$ & $+2.2\pm0.9$ & $-5.0\pm15.2$\\
\end{tabular}
\end{ruledtabular}
\end{table}

We note that there is slightly greater scatter in the two-dimensional rates. This scatter is independent of interpolation method, since the interpolation-free method in Eq.~(\ref{eq:contour}) gives, for instance in the $400$--$1500$~K window, comparable deviations of $-1.8\pm4.4$~meV for barrier values, as for the interpolated rates (which have deviations $-1.9\pm4.8$~meV). This deviation is rather due to a geometric observation that influences calculation convergence rates. Specifically, in one dimension, the crossing is a single point and hence the coupling factor $(Q^\ast-Q_0)^2$ is a constant. However, in two dimensions, the potential energy surfaces intersect at a curve, and thermal average of $|\mathbf g\cdot(\mathbf Q-\mathbf Q_0)|^2$ along this curve is $(L^\ast)^2$, together with a $\mathrm{Var}(L)$ term from the closed forms (i.e. Eq.~(18) in the main text) that grows with $k_BT$. The resulting factor is surface dependent, and takes the form $(1+a\,k_BT)$ in the prefactor; this contribution is absent from Eq.~(\ref{eq:fitform}) and biases the fitted barrier differently on each surface. Predicting $a$ from the curvature of $S$ and the tangential coupling at $\mathbf Q^\ast$ would remove the free parameter and refine such deviations.

\begin{figure}[h]
  \centering
  \includegraphics[width=0.5\linewidth]{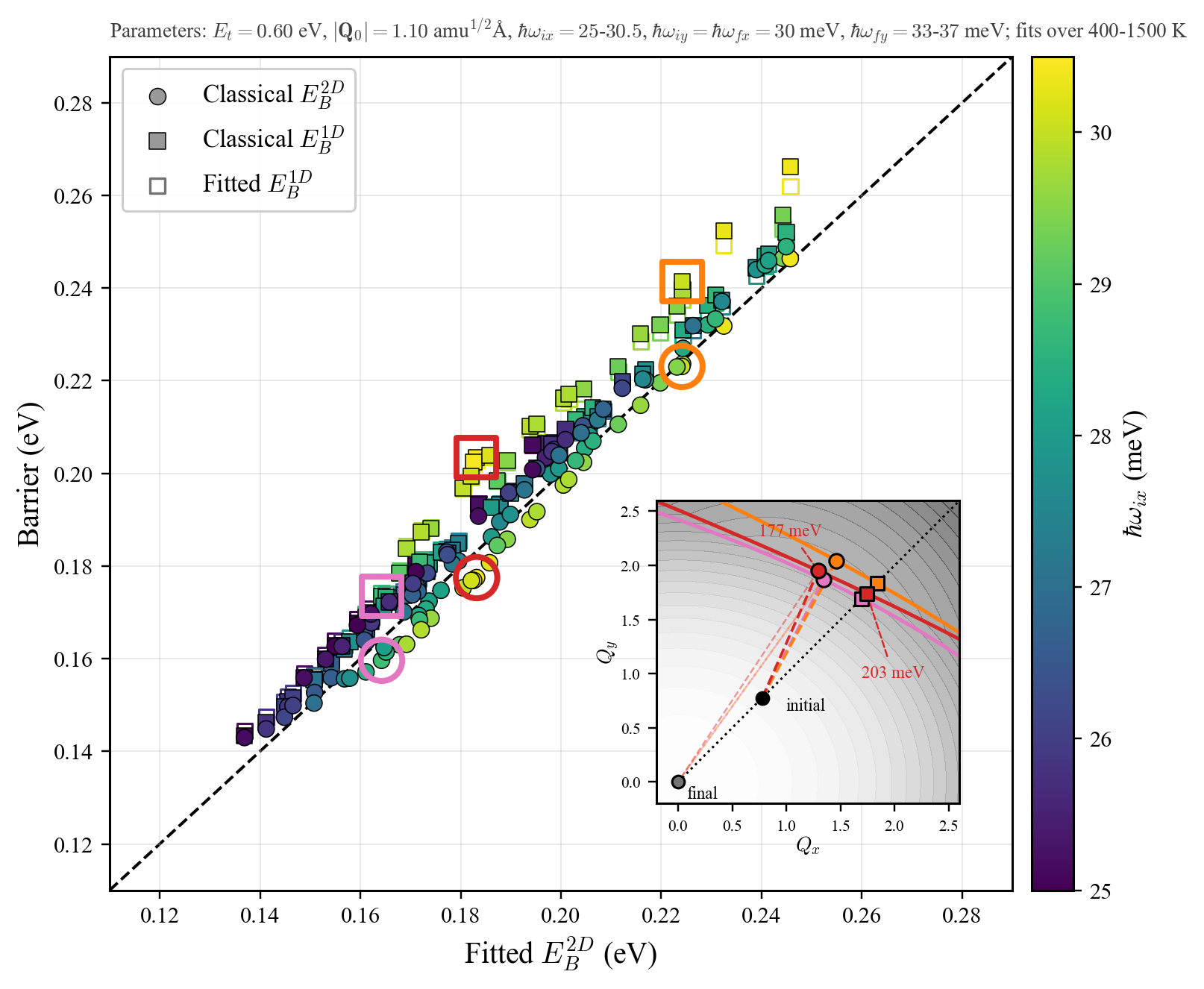}
  \caption{Fig.~1 of the text on an independent random sample of 100 harmonic surfaces, for $\hbar\omega_{ix}\in[25,30.5]$~meV, comparing high-temperature classical barriers (obtained for one-dimensional and two-dimensional calculations) and barriers from the quantum calculation (\ref{sm-textref1}-\ref{sm-textref2}). Inset: illustration of multidimensional lowering of the crossing point through progressions off of the displacement line (dotted) between initial and final minima to reach the minimum crossing point $\textbf{Q}^*$ for the three selected surfaces (orange, red, purple). Shaded lines indicate contours of the maximum of the initial and final potential energy surfaces.}
  \label{fig:random}
\end{figure}

Across anharmonicities, the correspondence between fitted barriers and classical barriers remains across cubic strengths (see Fig.~1 of the main text, as well as Table~\ref{tab:kappa}); the observation that $E_B^{\rm 2D}<E_B^{\rm 1D}$ also continues in the anharmonic case, both classically and for the fitted barriers. Moreover, an independent random sample, for 100 surfaces with frequencies taken in $\hbar\omega_{ix}\in[25,30.5]$~meV and $\hbar\omega_{fy}\in[33,37]$~meV gives the same correspondence (Fig.~\ref{fig:random}).

\begin{table}[h]
\caption{Anharmonic barrier comparison by cubic strength (within $400$-$1500$~K, Eq.~(\ref{eq:fitform})), and the largest multidimensional lowering among such $n$ surfaces.}
\label{tab:kappa}
\begin{ruledtabular}
\begin{tabular}{rcccc}
$\kappa$ (eV\,amu$^{-3/2}$\AA$^{-3}$) & $n$ & 1D fitted $-$ classical (meV) & fitted (2D) $-$ classical (2D), meV &
$\text{max}(E_B^{\rm 1D}-E_B^{\rm 2D})$ (meV)\\ \hline
$-0.0045$ & 16 & $-0.7\pm2.0$ & $-0.4\pm5.6$ & 62.8\\
$-0.0030$ & 17 & $-0.7\pm2.1$ & $-0.8\pm5.2$ & 54.8\\
$-0.0015$ & 18 & $-0.5\pm1.9$ & $-1.2\pm4.9$ & 48.2\\
$0$ & 91 & $-0.3\pm1.5$ & $-1.9\pm4.8$ & 42.7\\
$+0.0015$ & 20 & $-0.3\pm1.5$ & $-2.4\pm4.5$ & 38.0\\
$+0.0030$ & 20 & $0.0\pm1.3$ & $-3.0\pm4.4$ & 33.9\\
\end{tabular}
\end{ruledtabular}
\end{table}

We finally discuss evaluation of the minimum crossing point, and consequently the classical barrier, in multidimensional contexts. In general, for systems with $D > 1$, determining the minimum crossing point requires minimizing $V_i$ over the $(D - 1)$-dimensional crossing surface $S$. For separable harmonic surfaces, however, a simpler approach is possible. Writing $V_i=E_t+\sum_dk_{i,d}(Q_d-Q_{0d})^2$ and $V_f=\sum_dk_{f,d}Q_d^2$, with
$k_{\cdot,d}=\alpha(\hbar\omega_{\cdot,d})^2$, minimizing $V_i$ on $S$ may be performed using a Lagrange multiplier $\mu$ for the constraint $V_i=V_f$, such that $\partial_{Q_d}V_i=\mu\,\partial_{Q_d}(V_i-V_f)$ for every $d$. Therefore, we must have $k_{i,d}(1-\mu)(Q_d-Q_{0d})=-\mu k_{f,d}Q_d$, which forces the analytic solution
\begin{equation}
  Q^\ast_d(\mu)=Q_{0d}\,\frac{k_{i,d}(1-\mu)}{k_{i,d}(1-\mu)+\mu k_{f,d}}
  \label{eq:mu}
\end{equation}
such that $V_i(\textbf{Q}^*(\mu)) = V_f(\textbf{Q}^*(\mu))$ at the optimal value. This approach requires solving a single scalar equation for any $D$, and then the classical barrier can be determined explicitly by $E_B^{\rm 2D}=V_i(\mathbf Q^\ast)-E_t$. On the 100 harmonic surfaces of Fig.~\ref{fig:random}, Eq.~(\ref{eq:mu}) replicates the barriers resulting from constrained minimization on the crossing surface $S$ to $0.0007$~meV. For $k_{i,d}=k_{f,d}$, we have that $\mathbf Q^\ast=(1-\mu)\mathbf Q_0$ on the ray connecting the minima of PES, with $\mu=-(E_t-E_{r,\rm tot})/2E_{r,\rm tot}$, and the Henry-Lang barrier form arises. Lowering of the classical barrier $E_B$ therefore arises through curvature distinctions by $k_{i,d}\neq k_{f,d}$, which move $Q^\ast_d$ by a different contribution in each dimension. (We note that this existence of a single multiplier also arises within Marcus' treatment of the activated complex, and the multiplier $m$ plays the role of $\mu$ \cite{Marcus1965}.) Finally, for anharmonic separable surfaces, we can write $V_i=E_t+\sum_dV_{i,d}(Q_d)$ and $V_f=\sum_dV_{f,d}(Q_d)$, and the same Lagrange multiplier principle applies within each mode, such that $(1-\mu)\,V_{i,d}'(Q_d)=-\mu\,V_{f,d}'(Q_d)$, and hence for fixed $\mu$ each component $Q^\ast_d$ must solve a one-dimensional equation and $E_B^{2D}$ again follows from a series of independent scalar equations in $\mu$.

\section{Capture Asymptotics - Low and Finite-temperature}\label{sec:lowT}

We begin by presenting an alternative derivation of the one-dimensional low-temperature rate, which frames  the calculation for the multidimensional low-temperature and mid-temperature rate. Following such calculations, we present the correction to the mid-temperature interpolation in the case where the energy surfaces have unequal curvature. 

\subsection{Low-temperature cases}

First, we derive the low-temperature rate (Eq.~(11) in the main text) using a Fourier-space integral. Let $S = E_r/\hbar \omega$ be the Huang-Rhys factor. Then, we observe that the overlap contribution $|S(0,n)|^2=e^{-S}S^n/n!$ can be expressed as the $n$th Fourier coefficient of the generating function $G$ for the displaced oscillator, namely $G(\theta)=e^{S(\exp({i\theta})-1)}=\sum_{n = 0}^{\infty} |S(0,n)|^2e^{in\theta}.$  Moreover, since the desired low-temperature element is given by the square of the overlap, namely $W_0=|O(0,n)|^2=(n-S)^2|S(0,n)|^2/2\xi^2S$, it follows that the $(Q - Q_0)$ coupling enters through an $(n - S)^2$ prefactor. This prefactor also has a precise generating function, since we can observe that, with $-i\,d/d\theta$ acting as multiplication by $n$ in the generating function, the correspondence $\sum_n(n-S)^2|S(0,n)|^2e^{in\theta}=[Se^{i\theta}+S^2(e^{i\theta}-1)^2]\,G(\theta)$ holds. Using this generating function, we evaluate
\begin{equation}
  W_0=\frac{1}{2\pi}\int_{-\pi}^{\pi}d\theta\;\frac{Se^{i\theta}+S^2(e^{i\theta}-1)^2}{2\xi^2S}\, \cdot \exp({S\bigl(e^{i\theta}-1\bigr)-in\theta})
  \label{eq:1d-fourier}
\end{equation}
and we abbreviate the term on the right-hand side using $\exp({S(e^{i\theta}-1)-in\theta}) = \exp(f(\theta))$. We note, then, that the exponential term is stationary where $f'(\theta)=iSe^{i\theta}-in=0$ and hence $e^{i\theta^\ast}=n/S$ on the imaginary axis; at this point, we evaluate $f(\theta^\ast)=(n-S)-n\ln(n/S)$ and $f''(\theta^\ast)=-n$, and the slowly varying prefactor in (\ref{eq:1d-fourier}) takes the value $[n+(n-S)^2]/2\xi^2S$. If we expand $f$ to second order about $\theta^\ast$ and integrate the resulting Gaussian, we may write the standard result $1/(2\pi) \cdot  \int d\theta\,e^{f(\theta)}\simeq(2\pi)^{-1} \exp({f(\theta^\ast)}) \sqrt{2\pi/|f''(\theta^\ast)|}=e^{f(\theta^\ast)}/\sqrt{2\pi n}$, and hence evaluating this result with the $[n+(n-S)^2]/2\xi^2S$ prefactor gives
\begin{equation}
  \ln W_0\simeq(n-S)-n\ln\frac{n}{S}+2\ln|n-S|-\tfrac12\ln(2\pi n)-\ln(2\xi^2S),
\end{equation}
and hence substituting $n=E_t/\hbar\omega$ and $S=E_r/\hbar\omega$ gives \meq{11}, namely
\begin{align}
    \ln W_0 = \frac{1}{\hbar\omega}
    \left[ (E_t - E_r) - E_t \ln\frac{E_t}{E_r} \right]
    + 2\ln\!\left\lvert \frac{E_t - E_r}{\hbar\omega} \right\rvert
 -\tfrac{1}{2}\ln(2\pi E_t/\hbar\omega) - \ln(E_r/\hbar\omega),
    \label{eq:lowT-1d-sm}
  \end{align}
as desired. Therefore, writing $i\theta^\ast=\hbar\omega\lambda$, the stationary point becomes $\exp(i \theta^*) = \exp({\hbar\omega\lambda})=n/S=E_t/E_r$, which corresponds to the condition $E_d=E_{r,d}e^{\hbar\omega_d\lambda}$ that we observed in each mode across dimensions. Therefore, the two derivations of the one-dimensional low temperature rate allow for distinct interpretations for the stationary point, as the Stirling approach maximizes the emission probability over the energy released, such that $\lambda$ is the multiplier that reflects the released energy $E_t$, while the Fourier route determines the location at which the phase of the generating function is stationary,  selecting the same energy as the dominant contribution to the $n$-th coefficient.

In the situation for $D > 1$, the low-temperature rate follows by the same approach, which gives the identical result as \meq{14} using the approach in the End Matter (this is also a special case of the mid-temperature approach below). The resulting low-temperature rate is
\begin{equation}
  \ln W_0^{(D)}\approx\sum_d\frac{E_d-E_{r,d}}{\hbar\omega_d}-\lambda E_t-\tfrac12\ln\Bigl(2\pi\sum_d\hbar\omega_dE_d\Bigr)+\ln\bigl[(L^\ast)^2+\mathrm{Var}(L)\bigr],
  \label{eq:contD-sm}
\end{equation}
where $L^\ast=\sum_dg_db_d(E_d)$ is the coupling at the optimal partition and
\begin{equation}
  \mathrm{Var}(L)=\sum_dv_da_d^2-\frac{\bigl(\sum_dv_da_d\bigr)^2}{\sum_dv_d},\qquad
  v_d=\hbar\omega_dE_d,\qquad
  a_d=\frac{\partial L}{\partial E_d}=\frac{g_d}{2\hbar\omega_d\sqrt{\alpha E_{r,d}}},
  \label{eq:varL-sm}
\end{equation}
where $v_d$ is the variance of the energy released into mode $d$ and $a_d$ is the corresponding sensitivity of the coupling at this energetic mode.

\begin{figure}[!t]
  \centering
  \includegraphics[width=0.8\linewidth]{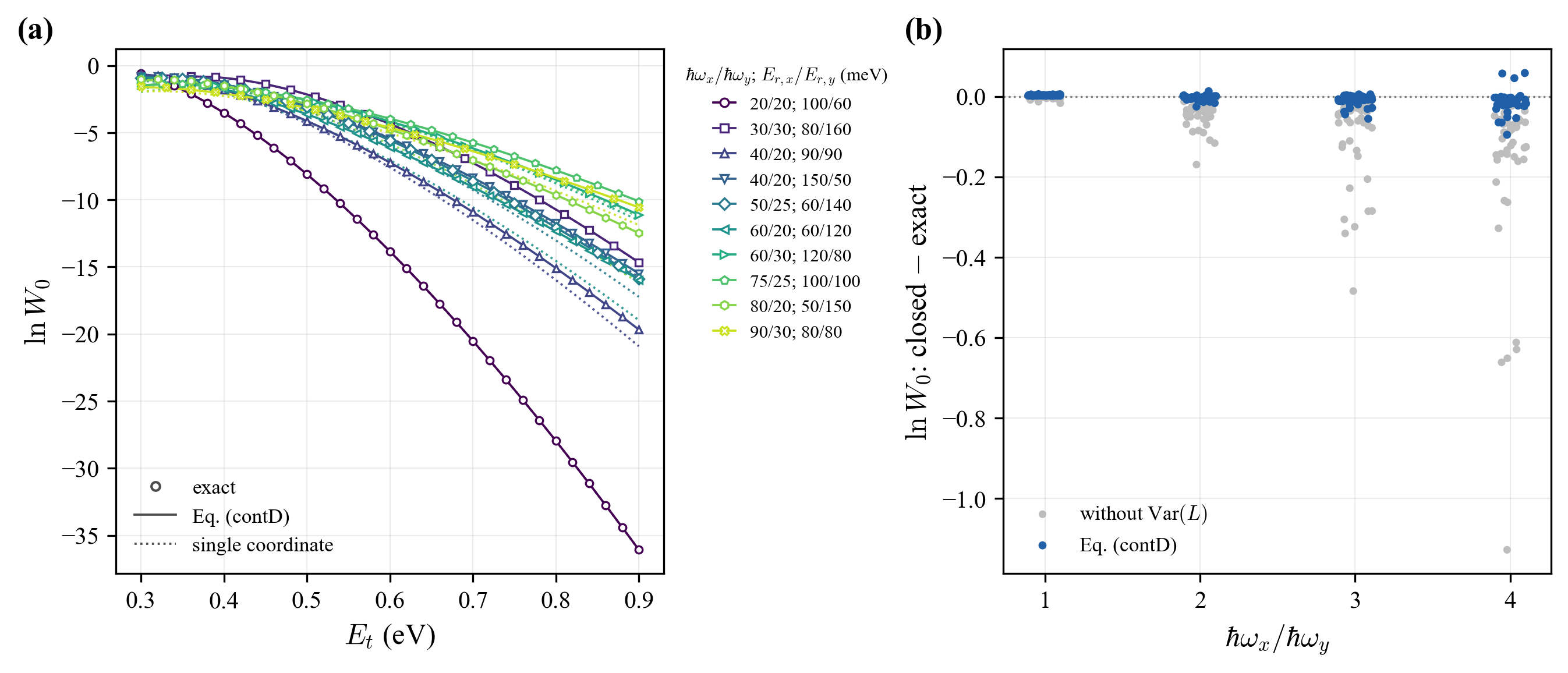}
  \caption{(a) $\ln(W_0)$ for varying $E_t$, with the exact sum (\ref{sm-textref1}) (marked), the approximation (\ref{eq:contD-sm}) (solid), and a single coordinate approximation (dotted), for ten surfaces with varying $\hbar\omega_x/\hbar\omega_y$ and energy dispersion $E_{r,x}/E_{r,y}$. (b) Error of Eq.~(\ref{eq:contD-sm}), when compared with the exact form (\ref{sm-textref1}) at $T=0$ over 200 random commensurate surfaces, with and without
  $\mathrm{Var}(L)$.}
  \label{fig:lowT}
\end{figure}

Fig.~\ref{fig:lowT}(a) compares the value of $\ln(W_0)$ from Eq. (\ref{eq:contD-sm}) with the exact results from (\ref{sm-textref1}), and in turn compares rates from a single coordinate approximation along the ray $\textbf{R}$ connecting the minima of the initial and final PES. For equal frequencies, the single-coordinate reduction matches the value of $\ln(W_0)$ from the $D > 1$ calculation, since the partition of the energy $E_t$ into each of the modes must occur in proportion to their reorganization energies, i.e. $E_d=E_{r,d}e^{\hbar\omega\lambda}$ gives $E_d\propto E_{r,d}$. However, under frequency dispersion, the optimal partition shifts energy toward the stiffer modes, which is not representable by a single coordinate; therefore, the reduction underestimates $\ln(W_0)$ by up to $1$ to $3$ units at large $E_t$. We also plot the error of equation (\ref{eq:contD-sm}) over 200 random
commensurate surfaces (Fig.~\ref{fig:lowT}(b), Table~\ref{tab:ratio}), and observe that under large curvature contrast, the term $\mathrm{Var}(L)$ is essential to the accuracy of low-temperature rates, with the maximum deviation being $0.095$ in $\ln(W_0)$ under the inclusion of the term.

\begin{table}[!t]
\caption{Error of \meq{14} at $T=0$ in $\ln W_0$ over 200 random commensurate surfaces
($\hbar\omega_y\in\{20,25,30\}$~meV, $E_{r,d}\in[40,200]$~meV, $E_t\in[0.40,0.95]$~eV, seed 11).}
\label{tab:ratio}
\begin{ruledtabular}
\begin{tabular}{cccc}
$\hbar\omega_x/\hbar\omega_y$ & $n$ & median, max $|\cdot|$ with $\mathrm{Var}(L)$ & max $|\cdot|$ without\\ \hline
1 & 62 & $+0.003$, $0.006$ & $0.017$\\
2 & 49 & $-0.003$, $0.025$ & $0.169$\\
3 & 48 & $-0.006$, $0.055$ & $0.484$\\
4 & 41 & $-0.012$, $0.095$ & $1.128$\\
\end{tabular}
\end{ruledtabular}
\end{table}

\subsection{Mid-temperature interpolation}

We now reproduce the mid-temperature form, using the Fourier method of Sec.~\ref{sec:exact}, which avoids the Debye expansion of \meq{16}. We begin with the full expression for the all-temperature rate as
\begin{equation}
  W_D(\tau)=\sum_{\{p_d\}}\delta\Bigl(E_t-\sum_d\hbar\omega_dp_d\Bigr)
  \Biggl[\sum_dg_d^2\,W_{\rm act}^d\prod_{d'\neq d}W_{\rm sp}^{d'}+\sum_{d\neq e}g_dg_e\,W_{\rm c}^dW_{\rm c}^e\prod_{d'\neq d,e}W_{\rm sp}^{d'}\Biggr]
  \label{eq:fT-start}
\end{equation}
where $W_{\text{sp}}, W_{\text{c}}, W_{\text{act}}$ are the spectator, cross-term, and active overlaps, as in Sec.~\ref{sec:exact}, and each line shape is evaluated at the net quanta $p_d = n - m$ released by the corresponding mode $d$ (noting, by conservation, that we must have $\sum_{d} \hbar \omega_d p_d = E_t$). For equal curvature, $V_f-V_i$ is linear in each $Q_d-Q_{0d}$, so that the matrix element of $Q_d-Q_{0d}$ between the initial and final levels is determined by the energy released. Therefore, $O_d(m,m+p)=-b_d(p) \cdot S_d(m,m+p)$ with $b_d(p)=(p\hbar\omega_d-E_{r,d})/2\hbar\omega_d\sqrt{\alpha E_{r,d}}$. Summing over thermally populated initial levels gives $W_{\rm act}^d=b_d^2W_{\rm sp}^d$ and $W_{\rm c}^d=-b_dW_{\rm sp}^d$, and the term in brackets collapses as follows:
\begin{equation}
  W_D(\tau)=\sum_{\{p_d\}}\delta\Bigl(E_t-\sum_d\hbar\omega_dp_d\Bigr)\,L^2\prod_dW_{\rm sp}^d(p_d)
  \label{delta-expansion-low-T-multidim}
\end{equation}
with the aforementioned $L = \sum_{d} g_d b_d(p_d)$. The rate is hence a sum over partitions of the products of spectator line-shapes, weighted by the coupling $L^2$ of each partition. Writing the $\delta$-function as a Fourier integral along $\lambda+it$, as in Sec.~\ref{sec:exact}, $\delta(x)=(2\pi)^{-1}\int dt\,e^{-(\lambda+it)x}$ for any real $\lambda$, such that the energy conservation principle may factorize as a product of $D$ exponential phases. Were $L$ independent of the partition, the sum would then separate into a product of Fourier transforms in each mode, namely $\widetilde W^d_{\rm sp}(-z)=\sum_pW^d_{\rm sp}(p)\,e^{z\hbar\omega_dp}$, with $z=\lambda+it$; however, since $L$ depends on the partition, we write its contribution as an average over partitions weighted by such products of transformed spectator line-shapes, $\langle L^2\rangle_z=\sum_{\{p_d\}}L^2\prod_dW^d_{\rm sp}e^{z\hbar\omega_dp_d}\big/\prod_d\widetilde W^d_{\rm sp}(-z)$. The rate is then
\begin{equation}
  W_D(\tau)=\frac{1}{2\pi}\int_{-\infty}^{\infty}dt\;\exp\Bigl[-(\lambda+it)E_t+\sum_d\ln\widetilde W^d_{\rm sp}\bigl(-\lambda-it\bigr)\Bigr]\,\bigl\langle L^2\bigr\rangle_{\lambda+it},
  \label{eq:fT-integral}
\end{equation}
and we set $\Phi(z)=-zE_t+\sum_d\ln\widetilde W^d_{\rm sp}(-z)$ to carry the dominant exponential dependence on the energetic partition, whereas $\langle L^2\rangle$ varies slowly. Our goal reduces to evaluation of $\exp(\Phi(z))$, after which the methods of Sec.~\ref{sec:exact} suffice.

In the equal-curvature case, $\Phi(z)$ may be evaluated as follows. Since the line shape of \meq{16} is a Bessel function of $p$, its Fourier transform follows from the generating function of the Bessel functions, $\sum_pI_p(x)u^p=\exp[x(u+u^{-1})/2]$, with $x=2S_d\sqrt{\bar n_d(\bar n_d+1)}$ and $u=e^{\hbar\omega_d\lambda}\sqrt{(\bar n_d+1)/\bar n_d}$, which gives
\begin{equation}
  \Phi(\lambda)=-\lambda E_t+\sum_dS_d\bigl[(\bar n_d+1)(e^{\hbar\omega_d\lambda}-1)+\bar n_d(e^{-\hbar\omega_d\lambda}-1)\bigr],
  \label{eq:Phi}
\end{equation}
in which $(\bar n_d+1)e^{\hbar\omega_d\lambda}$ describes the emission of a quantum of energy by mode $d$ and $\bar n_de^{-\hbar\omega_d\lambda}$ the corresponding absorption of a quantum of energy. 

We now determine the stationary point of $\Phi$. First, some algebraic identities may be established. We know $\bar n_d+1=e^{y_d}/2\sinh y_d$ and $\bar n_d=e^{-y_d}/2\sinh y_d$ upon setting $y_d=\hbar\omega_d/2\tau$, and hence $(\bar n_d+1)e^{x}-\bar n_de^{-x}=\sinh(y_d+x)/\sinh y_d$ upon rearrangement, which gives $(\bar n_d+1)e^{x}+\bar n_de^{-x}=\cosh(y_d+x)/\sinh y_d$ for any $x$. Setting $x = \hbar \omega_d \lambda$ to match (\ref{eq:Phi}) and differentiating, the condition that $\Phi'(\lambda^*) = 0$ is equivalent to the observation that $\sum_dE_d(\tau)=E_t$, where
\begin{align}
  E_d(\tau)=E_{r,d} \frac{\sinh(y_d+ x)}{\sinh(y_d)} = E_{r,d}\,\frac{\sinh[\hbar\omega_d(\tfrac{1}{2\tau}+\lambda)]}{\sinh(\hbar\omega_d/2\tau)}
  \label{eq:Ed}
\end{align}
is the energy released into mode $d$. This characterization therefore recovers the energy partition from the alternative approach in the End Matter. Differentiating once more gives the curvature \begin{align}\label{endmatter-curvature} \Phi''(\lambda^\ast)=\sum_dS_d(\hbar\omega_d)^2\cosh(y_d+\hbar\omega_d\lambda^\ast)/\sinh (y_d).\end{align} 
To reduce this expression, let $p_d=E_d/\hbar\omega_d$ as before and $z_d=S_d/\sinh (y_d)$. Then, we can write  $p_d=z_d\sinh(y_d+\hbar\omega_d\lambda^\ast)$; since $\cosh^2(\cdot) -\sinh^2(\cdot) =1$, the contribution in the sum of (\ref{endmatter-curvature}) is given by $z_d\cosh(y_d+\hbar\omega_d\lambda^\ast)=\sqrt{p_d^2+z_d^2}=\sigma_d$, so that $\Phi''(\lambda^\ast)=\sum_d(\hbar\omega_d)^2\sigma_d$. This curvature is positive, such that the sum of energies $E_d$ increases monotonically in $\lambda$ and therefore the stationary point $\lambda^\ast(\tau)$ is unique for every temperature $\tau$.

We now evaluate $\Phi$ at the stationary point $\lambda^*$. Since $x_d=\hbar\omega_d\lambda^\ast$, the summand of Eq.~(\ref{eq:Phi}) for mode $d$ becomes
\begin{align*}
  (\bar n_d+1)(e^{x_d}-1)+\bar n_d(e^{-x_d}-1)
  &=\bigl[(\bar n_d+1)e^{x_d}+\bar n_de^{-x_d}\bigr]-(2\bar n_d+1)
   =\frac{\cosh(y_d+x_d)}{\sinh y_d}-(2\bar n_d+1),
\end{align*}
and hence multiplying by $S_d$, using the substitution $S_d\cosh(y_d+x_d)/\sinh(y_d) =\sigma_d$, gives
\begin{align*}
  \Phi(\lambda^\ast)= - \lambda^* E_t + \sum_{d} S_d[\cosh(y_d + x_d)/\sinh(y_d) - (2 \overline{n}_d + 1)] = -\lambda^\ast E_t+\sum_d\bigl[\sigma_d-S_d(2\bar n_d+1)\bigr].
\end{align*}
We can also repackage the $\lambda^* E_t$ term using the conservation condition $E_t=\sum_dE_d=\sum_d\hbar\omega_dp_d$, such that $-\lambda^\ast E_t=-\sum_dp_d\,x_d$. Since the value of $x_d$ follows from inverting the condition that $p_d = z_d \sinh(y_d + x_d)$, where $y_d = \hbar \omega_d/(2 \tau)$ it follows that $x_d = \sinh^{-1}(p_d/z_d) - \hbar \omega_d/(2 \tau)$, and therefore the contribution of mode $d$ to $-\lambda^\ast E_t$ is $ -p_d\,x_d=\frac{\hbar\omega_dp_d}{2\tau}-p_d\sinh^{-1}\frac{p_d}{z_d}.$ Combining these two contributions, we observe
\begin{align*}
  \Phi(\lambda^\ast)=\sum_d\Bigl[-S_d(2\bar n_d+1)+\frac{\hbar\omega_dp_d}{2\tau}+\sigma_d-p_d\sinh^{-1}\frac{p_d}{z_d}\Bigr]=\sum_d\psi_d(E_d),
\end{align*}
which matches the form of \meq{17}. With these results, the integral of Eq.~(\ref{eq:fT-integral}) along $\lambda^\ast+it$, using $\Phi(\lambda^\ast+it)\simeq\Phi(\lambda^\ast)-\tfrac12\Phi''(\lambda^\ast)t^2$, gives $e^{\Phi(\lambda^\ast)}/\sqrt{2\pi\Phi''(\lambda^\ast)}$, scaled by the coupling $L^2$ at the stationary point. The coupling, $\langle L^2\rangle_{\lambda^* + it}$, is the average of $L^2$ over partitions in which the energy released into each mode fluctuates about $E_d$ with variance $(\hbar\omega_d)^2\sigma_d$, subject to the total remaining $E_t$, which gives $(L^\ast)^2+\mathrm{Var}(L)$ of the form of Eq.~(\ref{eq:varL-sm}), with $(\hbar\omega_d)^2\sigma_d$ in place of $\hbar\omega_dE_d$. Combining the exponent $\Phi(\lambda^*)$, prefactor, and coupling, we obtain
\begin{equation}
  \ln W_D(\tau)\approx\sum_d\psi_d(E_d)-\tfrac12\ln\Bigl(2\pi\sum_d(\hbar\omega_d)^2\sigma_d\Bigr)+\ln\bigl[(L^\ast)^2+\mathrm{Var}(L)\bigr],
  \label{eq-final-midt}
\end{equation}
which is \meq{18}. Moreover, at $T=0$, $\bar n_d=0$, Eq.~(\ref{eq:Phi}) reduces to $-\lambda E_t+\sum_dS_d(e^{\hbar\omega_d\lambda}-1)$, and hence the partition becomes $E_d=E_{r,d}e^{\hbar\omega_d\lambda}$, such that the curvature $\Phi''(\lambda^*)$ from (\ref{endmatter-curvature}) reduces to $\sum_d\hbar\omega_dE_d$, recovering Eq.~(\ref{eq:contD-sm}). It follows, hence, that the routes through partitions (in the End Matter) and stationary phase coincide at all temperatures, with the only required approximation being the Gaussian expansion about $\lambda^\ast$.

We now discuss the physical interpretation of the crossover into the classical limit. The terms in $\sigma_d=\sqrt{p_d^2+z_d^2}$ separate the temperature regimes for each mode $d$, since $p_d$ dominates at low temperature, where $\psi_d$ reduces to the emission probability $[E_d-E_{r,d}-E_d\ln(E_d/E_{r,d})]/\hbar\omega_d$ from Eq.~(13) of the main text, and $z_d$ dominates at high temperature, where $\psi_d$ becomes the classical Gaussian. Therefore, each mode crosses from quantum to classical behavior when $z_d=p_d$, or $\sinh(\hbar\omega_d/2k_BT)=E_{r,d}/E_d$, at $k_BT\gtrsim0.57\,\hbar\omega_d$. 
As the modes cross over, the partition of Eq.~(\ref{eq:Ed}) transforms from $E_d=E_{r,d}e^{\hbar\omega_d\lambda}$ to $E_d\propto E_{r,d}$, with $\lambda\tau\to(E_t-E_{r,\rm tot})/2E_{r,\rm tot}$ and $\mathbf Q^\ast=(1+\lambda\tau)\mathbf Q_0$, and therefore the Lagrange multiplier $\lambda$ setting the low-temperature partition also fixes the minimum crossing point at high temperature. In the classical limit, this coupling has a geometric interpretation; namely, $L^\ast=\mathbf g\cdot(\mathbf Q^\ast-\mathbf Q_0)$ is the electron-phonon coupling element at the minimum crossing point, and $\mathrm{Var}(L)\propto\tau$ is its variance over points of the crossing curve that the lattice reaches through thermal fluctuations about $\mathbf Q^\ast$. Therefore, in most cases, $(L^\ast)^2$ dominates and the prefactor is the Henry-Lang $T^{-1/2}$ form; in a small subset of cases, the electron-phonon coupling vanishes at the crossing point due to the orthogonality, $\textbf{g} \perp \textbf{Q}^* - \textbf{Q}_0$, and here capture proceeds only through these thermal fluctuations due to $\text{Var}(L)$, with the prefactor becoming $T\cdot T^{-1/2}=T^{+1/2}$ since $\text{Var}(L) \propto k_BT$. This crossover can also be evaluated using an effective Arrhenius barrier $E_{\text{act}}$; in particular, differentiating the rate of (\ref{eq-final-midt}),
\begin{equation}
  E_{\rm act}(\tau)\equiv-\frac{d\ln W(\tau)}{d(1/\tau)}\simeq\sum_d\varepsilon_d(\tau)
  +\tau^2 \cdot \frac{\partial}{\partial \tau}\left(-\tfrac12\ln\Bigl(2\pi\textstyle\sum_d(\hbar\omega_d)^2\sigma_d\Bigr)+\ln\langle L^2\rangle\right), \,  \, \,
  \varepsilon_d=\frac{\hbar\omega_d}{2}\Bigl[\sigma_d\coth y_d-p_d-\frac{S_d}{\sinh^2y_d}\Bigr],
  \label{eq:Eact}
\end{equation}
where $\varepsilon_d$ is therefore the corresponding activation energy carried by mode $d$. At low temperature, each variational coordinate therefore only contributes through thermal population, since we have the asymptotic form $\varepsilon_d\to A_d\hbar\omega_de^{-\hbar\omega_d/\tau}$ with $A_d=(E_d-E_{r,d})^2/(\hbar\omega_dE_d)$, and therefore the effective activation energy (assuming an Arrhenius-type ansatz) is dominated by the softest modes with lowest $\hbar \omega_d$; at high temperature, however, $\sum_d\varepsilon_d\to E_B$, and the prefactor contributes $-\tau/2$ to form the $T^{-1/2}$ factor together with $\tau \cdot \mathrm{Var}(L)/\langle L^2\rangle$ from the coupling.

\begin{figure}[t]
  \centering
  \includegraphics[width=0.85\linewidth]{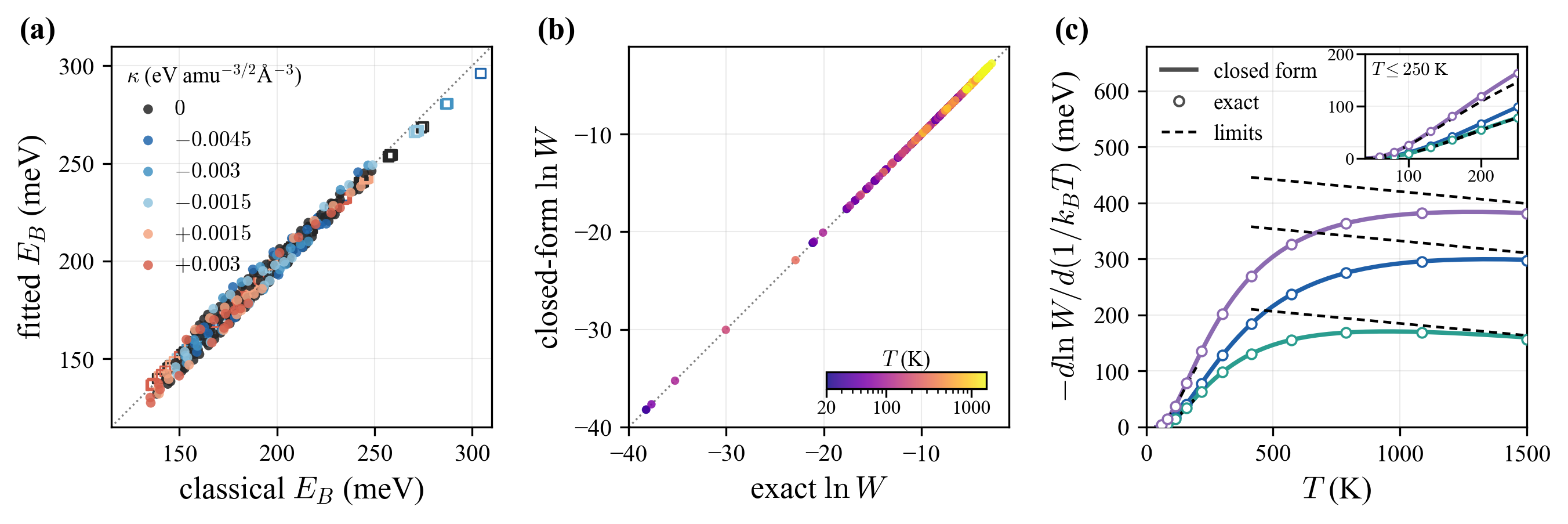}
\caption{(a) Fitted against classical barriers for $182$ surfaces, with circles for 2D and squares for 1D rates, colored by the cubic anharmonicity $\kappa$; fitted barriers follow from Eq.~(\ref{eq:fitform}) between $400$ and $1500$~K. Surfaces sample $\hbar\omega_{iy}=\hbar\omega_{fx}=30$~meV, $\hbar\omega_{ix}\in[25,32]$~meV, $\hbar\omega_{fy}\in[33,37]$~meV, $E_t=0.60$~eV and $Q_{0x}=Q_{0y}=1.1/\sqrt2$~amu$^{1/2}$\AA, with $\kappa\in\{0,\pm0.0015,\pm0.003,-0.0045\}$~eV\,amu$^{-3/2}$\AA$^{-3}$ on both vibrational modes of both surfaces. (b) The mid-temperature form (\ref{eq-final-midt}) against the exact sum for $40$ surfaces between $20$ and $1500$~K, with $\hbar\omega_y\in\{20,25,30\}$~meV, $\omega_x/\omega_y\in\{1,2,3\}$, $E_{r,d}\in[0.05,0.20]$~eV and $E_t\in[0.50,0.90]$~eV. (c) Apparent activation energy from \meq{18} (lines) and the exact sum (circles), with the low- and high-temperature limits (dashed), for the reference surface ($\hbar\omega_{x,y}=40,20$~meV, $E_{r,d}=0.09$~eV, $E_t=0.70$~eV) and two surfaces of (b).}
  \label{fig:corr}
\end{figure}

\textit{Corroborations}. Fig.~\ref{fig:corr}(c) studies these effective activation barriers numerically from Eq.~\eqref{eq:Eact}, comparing to the values from Eq.~(\ref{sm-textref1}) on surfaces between $60$ and $1500$~K; the two agree to within $1.3$~meV throughout, and both approach the low- and high-temperature limits (dashed) only at the ends of this range. Between such limits, the effective activation energy $E_{\rm act}$ remains well below $E_B$, at $128$~meV against $376$~meV at $300$~K on the surface with $\hbar\omega=40, 20$~meV; therefore, the convergence to $E_B$ is fairly slow, and $E_{\text{act}}$ should be used as a substitute for $E_B$ in suitably low-temperature regimes. Moreover, over 40 pairs of PES, and at temperatures between $20$ and $1500$~K, Eq.~(\ref{eq-final-midt}) reproduces the exact sum (\ref{sm-textref1}) with a median deviation of $0.003$ in $\ln W(\tau)$, with $90\%$ of points within $0.022$ (Fig. \ref{fig:corr}(b), Table \ref{tab:finiteT}); omitting $\mathrm{Var}(L)$ worsens these to $-0.020$, $0.094$ and $0.33$. As evidenced in the last three columns of Table ~\ref{tab:finiteT}, the $\text{Var}(L)$ term has a more crucial effect when the ratio $\hbar \omega_x/\hbar \omega_y$ is larger.

\begin{table}[t]
\caption{Discrepancies of the mid-temperature interpolant (\ref{eq-final-midt}) over 40 surfaces with $E_{r,d}\in[40,200]$~meV, $E_t\in[0.50,0.90]$~eV, estimated as $\ln(W)$ for the exact calculation (\ref{sm-textref1}) subtracted from (\ref{eq-final-midt}), and with and without $\mathrm{Var}(L)$.}
\label{tab:finiteT}
\begin{ruledtabular}
\begin{tabular}{rccccc}
 & \multicolumn{3}{c}{with $\mathrm{Var}(L)$} & \multicolumn{2}{c}{without}\\
$T$ (K) & median & 90\% of $|\cdot|$ & max $|\cdot|$ & median & max $|\cdot|$\\ \hline
20 & $-0.002$ & 0.009 & 0.017 & $-0.017$ & 0.124\\
101 & $-0.002$ & 0.010 & 0.018 & $-0.019$ & 0.132\\
173 & $-0.005$ & 0.014 & 0.023 & $-0.022$ & 0.151\\
297 & $-0.009$ & 0.020 & 0.031 & $-0.028$ & 0.176\\
510 & $-0.011$ & 0.025 & 0.039 & $-0.034$ & 0.208\\
874 & $-0.006$ & 0.031 & 0.035 & $-0.035$ & 0.254\\
1500 & $+0.002$ & 0.045 & 0.129 & $-0.013$ & 0.325\\ \hline
ratio 1 (12 surfaces) & $+0.003$ & & 0.051 & & 0.051\\
ratio 2 (13 surfaces) & $-0.004$ & & 0.129 & & 0.154\\
ratio 3 (15 surfaces) & $-0.011$ & & 0.075 & & 0.325\\
\end{tabular}
\end{ruledtabular}
\end{table}

\subsection{Unequal-curvature scenario}

Finally, we note that prior derivations of the multidimensional, all-temperature situation assumed equal curvatures of the initial and final PES. For unequal initial and final curvature we follow a similar route of the imaginary-time integral, with two modified steps. First, Eq.~(\ref{eq:fT-start}) holds for any curvature, but $V_f(\textbf{Q})-V_i(\textbf{Q})$ is now quadratic in each $Q_d-Q_{0d}$, and therefore the matrix element $O_d(m,n)$ is no longer fixed by the energy released. The relations $W_{\rm act}^d=b_d^2W_{\rm sp}^d$ and $W_{\rm c}^d=-b_dW_{\rm sp}^d$ then fail, and the bracket of Eq.~(\ref{eq:fT-start}) does not collapse to $L^2$. We therefore must use all three transformed line shapes, and instead define the ratios $b_d(z)=-\frac{\widetilde W^d_{\rm c}(-z)}{\widetilde W^d_{\rm sp}(-z)}, a_d(z)=\frac{\widetilde W^d_{\rm act}(-z)}{\widetilde W^d_{\rm sp}(-z)}$ as complex-analytic functions; these are the corresponding mean, and mean squared, respectively, of the ratio of the couplings $X_d=-O_d(m,n)/S_d(m,n)$ for a single transition, averaged over the transitions of mode $d$ with thermal weightings $w_m|S_d(m,n)|^2 \exp({z\varepsilon_{mn}})$. Writing the $\delta$-function for energy conservation in (\ref{delta-expansion-low-T-multidim}) as Fourier integral as before, we can write the rate as
\begin{align}
  W_D(\tau)&=\frac{1}{2\pi}\int_{-\infty}^{\infty}dt\;e^{-zE_t}\Biggl[\sum_dg_d^2\,\widetilde W^d_{\rm act}(-z)\prod_{d'\neq d}\widetilde W^{d'}_{\rm sp}(-z)+\sum_{d\neq e}g_dg_e\,\widetilde W^d_{\rm c}(-z)\,\widetilde W^e_{\rm c}(-z)\prod_{d'\neq d,e}\widetilde W^{d'}_{\rm sp}(-z)\Biggr]\nonumber\\
  &=\frac{1}{2\pi}\int_{-\infty}^{\infty}dt\;e^{\Phi(z)}\Bigl[\sum_dg_d^2a_d(z)+\sum_{d\neq e}g_dg_e\,b_d(z)\,b_e(z)\Bigr]
   =\frac{1}{2\pi}\int_{-\infty}^{\infty}dt\;e^{\Phi(z)}\Bigl[L(z)^2+\sum_dg_d^2\bigl(a_d(z)-b_d(z)^2\bigr)\Bigr],
  \label{eq:uc-W}
\end{align}
with $\Phi$ being identical to Eq.~(\ref{eq:fT-integral}) and $L=\sum_dg_db_d$. The last term $\sum_{d} g_d^2 (a_d(z) - b_d(z)^2)$ is the crucial deviation from the equal-curvature case, and corresponds to the variance of the coupling ratio $X_d$ over the transitions of mode $d$. We note that this term also vanishes for equal curvature, since every transition releasing energy $\varepsilon$ must satisfy $X_d=b_d(\varepsilon)$.

Despite $\Phi(z)=-zE_t+\sum_d\ln\widetilde W^d_{\rm sp}(-z)$ being identical in form, $\widetilde W^d_{\rm sp}$ is no longer a Bessel function, and hence Eq.~(\ref{eq:Phi}) has no closed form. Nonetheless, we may still expand $\Phi(z)$ about its stationary point $z = \lambda^*$; hence, the expressions $\frac{\partial}{\partial \lambda} \ln\widetilde W^d_{\rm sp}$ and $\frac{\partial^2}{\partial \lambda^2} \ln\widetilde W^d_{\rm sp}$ give the mean $E_d$ and variance $v_d$ of the energy released by the mode $d$, such that $E_d = \frac{\partial}{\partial \lambda} \ln\widetilde W^d_{\rm sp}(-\lambda^\ast)$ and $v_d = \frac{\partial^2}{\partial \lambda^2} \ln\widetilde W^d_{\rm sp}(- \lambda^*)$ under such a stationary point $\lambda^*$. Each $v_d$ is positive, so the curvature $\Phi''(\lambda^*)$ is positive and $\lambda^\ast$ is again unique. As before, the integral of Eq.~(\ref{eq:uc-W}) along $\lambda^\ast+it$, using $\Phi(\lambda^\ast+it)\simeq\Phi(\lambda^\ast)-\tfrac12\Phi''(\lambda^\ast)t^2$ with $\Phi''(\lambda^\ast)=\sum_dv_d$, gives the form $e^{\Phi(\lambda^\ast)}/\sqrt{2\pi\sum_dv_d}$, scaled by the term of (\ref{eq:uc-W}) in brackets at the stationary point. Moreover, we still have the decomposition at the stationary point of $\Phi(\lambda^\ast)=\sum_d\psi_d(E_d)$ with $\psi_d(E_d)=\ln\widetilde W^d_{\rm sp}(-\lambda^\ast)-\lambda^\ast E_d$. 

To evaluate the slowly varying coupling, we average over partitions as before, with the energy released into each mode fluctuating about $E_d$ with variance $v_d$. At the stationary point $\lambda^*$, the term in brackets within  Eq.~(\ref{eq:uc-W}) is the mean square of the coupling $\sum_dg_dX_d$ over transitions in which each mode releases its energy independently, with mean $\bigl\langle\sum_dg_dX_d\bigr\rangle=L^\ast=\sum_dg_db_d(\lambda^\ast)$ and variance $\mathrm{Var}\bigl(\sum_dg_dX_d\bigr)=\sum_dg_d^2\bigl(a_d-b_d^2\bigr)$. Energy conservation retains only transitions whose total released energy $\varepsilon=\sum_d\varepsilon_d$ equals $E_t$, and therefore we require the term $\langle (\sum_dg_dX_d)^2 | \eps \rangle = (\langle \sum_d g_d X_d | \eps \rangle) ^2 + \text{Var}( \sum_d g_d X_d | \eps ) .$

\begin{figure}[t]
  \centering
  \includegraphics[width=0.75\linewidth]{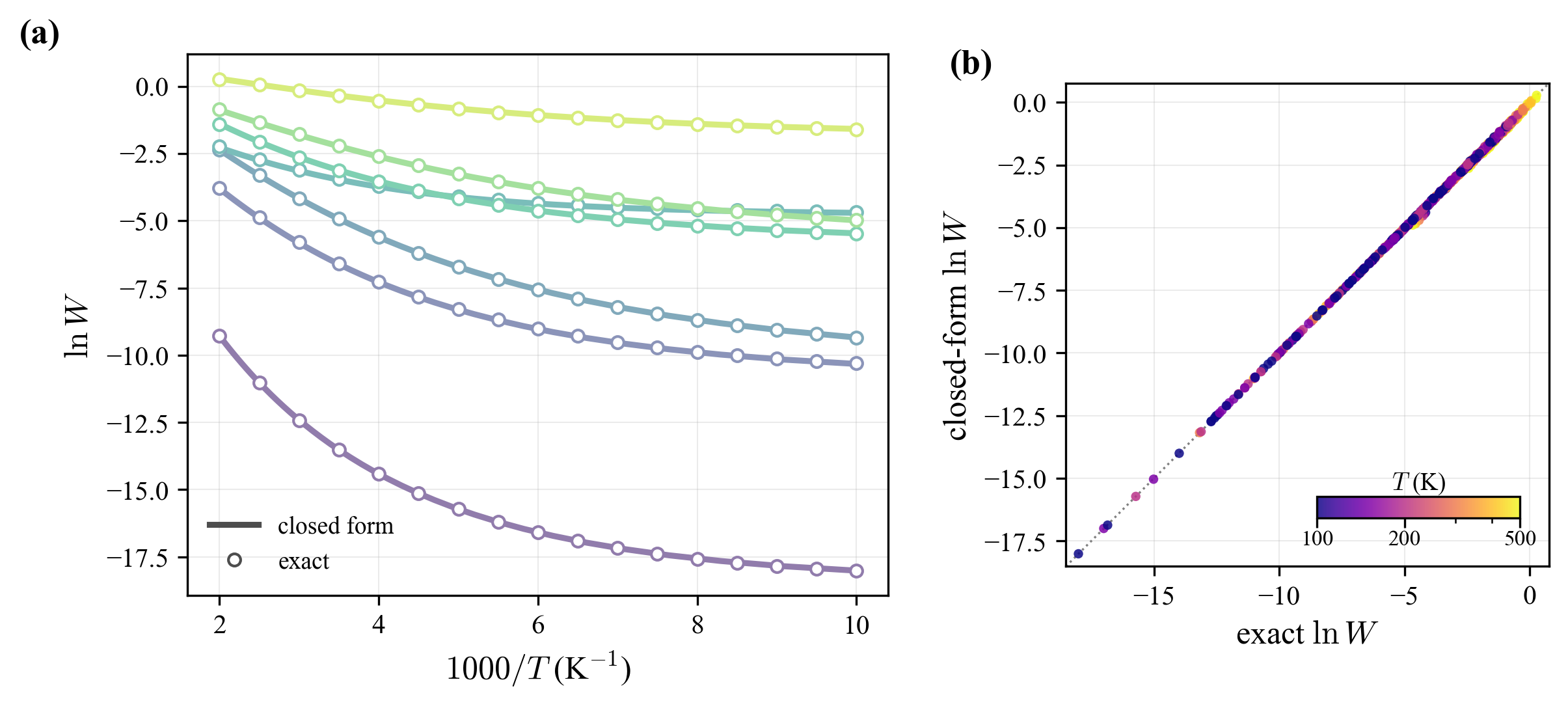}
  \caption{Mid-temperature line shapes for unequal initial and final curvatures. (a) $\ln(W)$ against $1000/T$ for seven surfaces, from Eq.~(\ref{eq:uc-lnW}) (lines) and the exact integrals \eqref{eq:contour} (circles); (b) Eq.~(\ref{eq:uc-lnW}) against the exact rate for $146$ surfaces between $100$ and $500$~K. Parameters sample from $\hbar\omega_{i,d}\in[18,45]$~meV, $\omega_{f,d}/\omega_{i,d}\in[0.75,1.35]$, $E_{r,d}\in[0.04,0.18]$~eV and $E_t\in[0.45,0.90]$~eV.}
  \label{fig:uc}
\end{figure}

The first term simply evaluates to $(L^\ast)^2$. To compute the second term, we use the law of total variance, $\mathrm{Var}\left(\sum_dg_dX_d\right)=\mathrm{Var}\left(\left\langle\sum_dg_dX_d\,|\,\varepsilon\right\rangle \right)+  \langle \text{Var}(\sum_{d} g_d X_d) | \eps \rangle$. The left-hand side evaluates as $\mathrm{Var}(\sum_d g_d X_d) = \sum_{d} g_d^2 (a_d - b_d^2)$, and expanding the first term on the right-hand side to  linear order in $\varepsilon-E_t$ gives $\bigl\langle\sum_dg_dX_d\,|\,\varepsilon\bigr\rangle\simeq L^\ast+c\,(\varepsilon-E_t)$ at fixed total energy, with $c=\mathrm{Cov}\bigl(\sum_dg_dX_d,\varepsilon\bigr)/\mathrm{Var}(\varepsilon)$. Since we can write $ \frac{\partial}{\partial \lambda} b_d=\mathrm{Cov}(X_d,\varepsilon_d)$, under the independence of different modes, we have $\mathrm{Cov}\bigl(\sum_dg_dX_d,\varepsilon\bigr)=\sum_dg_d\,\partial_\lambda b_d$ and $\mathrm{Var}(\varepsilon)=\sum_dv_d$. Therefore, we have $\mathrm{Var}\left(\left\langle\sum_dg_dX_d\,|\,\varepsilon\right\rangle \right) = c^2\,\mathrm{Var}(\varepsilon)=\bigl(\sum_dg_d\,\partial_\lambda b_d\bigr)^2/\sum_dv_d$, and hence we may compute $\langle \text{Var}(\sum_d g_d X_d) | \eps \rangle$ by subtracting the two terms, which immediately gives the mean-square average of the coupling by
\begin{equation}\Bigl\langle\Bigl(\sum_dg_dX_d\Bigr)^2\,\Big|\,\varepsilon= E_t\Bigr\rangle
  = \left(\langle \sum_d g_d X_d | \eps \rangle \right) ^2 + \text{Var}\left( \sum_d g_d X_d | \eps \right) =\Bigl(\sum_dg_db_d\Bigr)^2+\sum_dg_d^2\bigl(a_d-b_d^2\bigr)-\frac{\bigl(\sum_dg_d\,\partial_\lambda b_d\bigr)^2}{\sum_dv_d}.
  \label{eq:uc-avg}
\end{equation}
and simplifying the coupling factor gives the mid-temperature interpolant for unequal curvature,
\begin{equation}
  \ln( W_D(\tau)) \approx \sum_d\psi_d(E_d) - \tfrac12\ln\Bigl(2\pi\sum_dv_d\Bigr) +\ln\Bigl[(L^\ast)^2+\mathrm{Var}(L)+\sum_dg_d^2\bigl({a_d-b_d^2} {-\,v_ds_d^2}\bigr)\Bigr],
  \label{eq:uc-lnW}
\end{equation}
where we set $s_d = \frac{\partial}{\partial \lambda} b_d/v_d$. The second term of the term in brackets above constitutes the variance of the coupling over the transitions across modes, and the third term removes the component of this variance that depends on the total energy released (as this is forbidden by conservation). For equal curvature, the term vanishes, and Eq.~(\ref{eq:uc-lnW}) reduces to Eq.~(\ref{eq-final-midt}). On $146$ two-dimensional surfaces with randomly selected $\hbar\omega_{i,d}\in[18,45]$~meV, $\omega_{f,d}/\omega_{i,d}\in[0.75,1.35]$, $E_{r,d}\in[0.04,0.18]$~eV and $E_t\in[0.45,0.90]$~eV, between $100$ and $500$~K, Eq.~(\ref{eq:uc-lnW}) reproduces the exact rate \eqref{eq:contour} with a median deviation of $-0.037$ in $\ln(W)$, with $90\%$ of points within $0.092$ (Fig.~\ref{fig:uc}).

\subsection{Duschinsky rotation}

We now extend the mid-temperature interpolant to surfaces whose principal axes are rotated, where the Hamiltonians no longer separate. We write the rate as a single Fourier integral over full-dimensional traces, evaluate these traces in closed form for harmonic surfaces, and probe the accuracy of our results.

Firstly, when the principal axes of the final surface are rotated relative to those of the initial surface, the final curvature matrix becomes $K_f(\theta)=R(\theta)^{\rm T}{\rm diag}(k_{f,x},k_{f,y})R(\theta)$, with $R(\theta)$ denoting the rotation by $\theta$; in the coordinates of the initial modes, this contribution adds a coupling term of the form $Q_xQ_y$ to the potential $V_f$. The final Hamiltonian hence no longer separates into the modes of the initial surface, so that the factorization of the matrix element in \meq{8} and the per-mode line shapes of Eq.~(\ref{eq:uc-W}) are not applicable. However, the Fourier representation of the rate in Sec.~\ref{sec:exact} allows for a closed-form expression for $W_D(\tau)$. Since $w_m=e^{-E_{i,m}/\tau}/Z_i$, the methods of Sec.~\ref{sec:exact} specify the line shape as \[W_D(\tau) = \sum_{m,n}w_m|\langle\chi_{i,m}|A|\chi_{f,n}\rangle|^2\delta(E_t-\varepsilon_{mn}) = \frac{1}{2\pi} \cdot \int dt\,e^{-zE_t}\sum_{m,n}e^{-aE_{i,m}}e^{-bE_{f,n}}|\langle\chi_{i,m}|A|\chi_{f,n}\rangle|^2/Z_i;\] we can write this double sum as the trace ${\rm Tr}[e^{-aH_i}Ae^{-bH_f}A]/Z_i$ with $a=1/\tau+z$ and $b=-z$, so that
\begin{equation}
  W_D(\tau)=\frac{1}{2\pi}\int_{-\infty}^{\infty}dt\;e^{-zE_t}F(z)K(z),\qquad
  F(z)=\frac{{\rm Tr}\bigl[e^{-aH_i}e^{-bH_f}\bigr]}{Z_i},\qquad
  K(z)=\frac{{\rm Tr}\bigl[e^{-aH_i}Ae^{-bH_f}A\bigr]}{{\rm Tr}\bigl[e^{-aH_i}e^{-bH_f}\bigr]},
  \label{eq:dus-W}
\end{equation}
with $z=\lambda+it$, $a=1/\tau+z$, $b=-z$ and $A=\mathbf g\cdot(\hat{\mathbf Q}-\mathbf Q_0)$. Thus, $F$ is the Laplace transform of the full spectator line shape; for separable modes, this takes the form of the product $F(z) = \prod_d\widetilde W^d_{\rm sp}(-z)$, and $K$ is the coupling of Eq.~(\ref{eq:uc-W}), evaluated here without reference to individual modes. The stationary point of $\Phi(\lambda)=-\lambda E_t+\ln F(\lambda)$ therefore fixes a single Lagrange multiplier $\lambda^\ast$ as before, with $\Phi''(\lambda^\ast)=\partial_\lambda^2\ln F$ in place of $\sum_dv_d$, and
\begin{equation}
  \ln W_D\approx-\lambda^\ast E_t+\ln F(\lambda^\ast)-\tfrac12\ln\bigl(2\pi\Phi''\bigr)+\ln\Bigl[K-\frac{K''}{2\Phi''}+\frac{K'\Phi'''}{2\Phi''^2}+K\Bigl(\frac{\Phi''''}{8\Phi''^2}-\frac{5\Phi'''^2}{24\Phi''^3}\Bigr)\Bigr],
  \label{eq:dus-lnW}
\end{equation}
where the term in brackets averages the coupling to second order about $\lambda^\ast$. For separable modes, $\ln F=\sum_d\ln\widetilde W^d_{\rm sp}$ and Eq.~(\ref{eq:dus-lnW}) reduces to Eq.~(\ref{eq:uc-lnW}). Moreover, Eq.~(\ref{eq:dus-lnW}) requires only $F$ and $K$ on the real axis, whether or not the modes separate.

For harmonic surfaces, both traces $F(z), K(z)$ may be evaluated in closed form at any angle $\theta$. We now specify such expressions, using coordinates weighted by mass. First, fix an arbitrary Hamiltonian $H=\tfrac12\hat{\mathbf p}^2+\tfrac12(\hat{\mathbf Q}-\mathbf c)^{\rm T}\Omega^2(\hat{\mathbf Q}-\mathbf c)$, with minimum of value $\mathbf c$ and symmetric frequency matrix $\Omega$. The imaginary-time propagator, for arbitrary $\tau'$, is
\begin{equation}
  \langle\mathbf x|e^{-\tau'H}|\mathbf y\rangle=\det\!\Bigl[\frac{\Omega}{2\pi\hbar\sinh(\tau'\hbar\Omega)}\Bigr]^{1/2}
  \exp\Bigl\{-\frac{1}{2\hbar}\bigl[(\mathbf x-\mathbf c)^{\rm T}C(\mathbf x-\mathbf c)+(\mathbf y-\mathbf c)^{\rm T}C(\mathbf y-\mathbf c)-2(\mathbf x-\mathbf c)^{\rm T}S(\mathbf y-\mathbf c)\bigr]\Bigr\},
  \label{eq:dus-mehler}
\end{equation}
where $C=\Omega\coth(\tau'\hbar\Omega)$ weights each of the endpoints $\textbf{x}$ and $\textbf{y}$ under the propagation, and $S=\Omega\,{\rm csch}(\tau'\hbar\Omega)$ couples the two endpoints.

We now apply this result to our case. The initial surface has $\Omega_i={\rm diag}(\omega_{i,x},\omega_{i,y})$ and $\mathbf c=\mathbf Q_0$, while the final surface has $\Omega_f=R^{\rm T}{\rm diag}(\omega_{f,x},\omega_{f,y})R$ and $\mathbf c=0$, so that rotations only contribute towards $\Omega_f$. We thus write the spectator trace $F(z)$ in position space as \[F(z)=1/Z_i \cdot \int d\mathbf x\,d\mathbf y\,\langle\mathbf x|e^{-aH_i}|\mathbf y\rangle\langle\mathbf y|e^{-bH_f}|\mathbf x\rangle,\] yielding two propagators. We denote the matrices $C_a,S_a$ as precisely the matrices $C,S$ of Eq.~(\ref{eq:dus-mehler}) for $\Omega_i$ at $\tau'=a$, and similarly we let $C_b,S_b$ be the corresponding matrices for $\Omega_f$ at $\tau'=b$. We thus use Eq.~(\ref{eq:dus-mehler}) to evaluate each propagator, noting that $\mathbf x$ and $\mathbf y$ are the two points at which the initial and final propagators meet. Specifically, we take $\mathbf c=\mathbf Q_0$ and $\tau'=a$ for $\langle\mathbf x|e^{-aH_i}|\mathbf y\rangle$ and $\mathbf c=0$ and $\tau'=b$ for $\langle\mathbf y|e^{-bH_f}|\mathbf x\rangle$. The exponential terms in (\ref{eq:dus-mehler}) give the contribution
\begin{equation}
  -\frac{1}{2\hbar}\Bigl[(\mathbf x-\mathbf Q_0)^{\rm T}C_a(\mathbf x-\mathbf Q_0)+(\mathbf y-\mathbf Q_0)^{\rm T}C_a(\mathbf y-\mathbf Q_0)-2(\mathbf x-\mathbf Q_0)^{\rm T}S_a(\mathbf y-\mathbf Q_0)
  +\mathbf x^{\rm T}C_b\mathbf x+\mathbf y^{\rm T}C_b\mathbf y-2\mathbf x^{\rm T}S_b\mathbf y\Bigr].
\end{equation}
Simplifying gives the exponential dependence as $\exp(-\tfrac12\mathbf u^{\rm T}M\mathbf u+J^{\rm T}\mathbf u+c_0)$ for $\mathbf u=(\mathbf x,\mathbf y)$, where we set the matrix $M$ as $M=\hbar^{-1}\bigl(\begin{smallmatrix}C_a+C_b&-(S_a+S_b)\\-(S_a+S_b)&C_a+C_b\end{smallmatrix}\bigr)$ to include all of the terms that are quadratic in $\textbf{u}$ from both propagators;
$J=\hbar^{-1}\bigl(\begin{smallmatrix}(C_a-S_a)\mathbf Q_0\\(C_a-S_a)\mathbf Q_0\end{smallmatrix}\bigr)$, which includes the linear term due to displacement of the minimum coordinate by $\mathbf Q_0$; and $c_0=-\hbar^{-1}\mathbf Q_0^{\rm T}(C_a-S_a)\mathbf Q_0$ as a constant. We then evaluate the Gaussian integral for the given quadratic form as \[\int d^4u\,e^{-\frac12\mathbf u^{\rm T}M\mathbf u+J^{\rm T}\mathbf u+c_0}=(2\pi)^2(\det M)^{-1/2}e^{c_0+\frac12J^{\rm T}M^{-1}J},\] which forces the following description of $F(z)$:
\begin{equation}
  \ln F(z)=\tfrac12\ln\det\frac{\Omega_i}{2\pi\hbar\sinh(a\hbar\Omega_i)}+\tfrac12\ln\det\frac{\Omega_f}{2\pi\hbar\sinh(b\hbar\Omega_f)}+2\ln2\pi-\tfrac12\ln\det M+c_0+\tfrac12J^{\rm T}M^{-1}J-\ln Z_i.
  \label{eq:dus-F}
\end{equation}
\begin{figure}[t]
  \centering
  \includegraphics[width=0.85\linewidth]{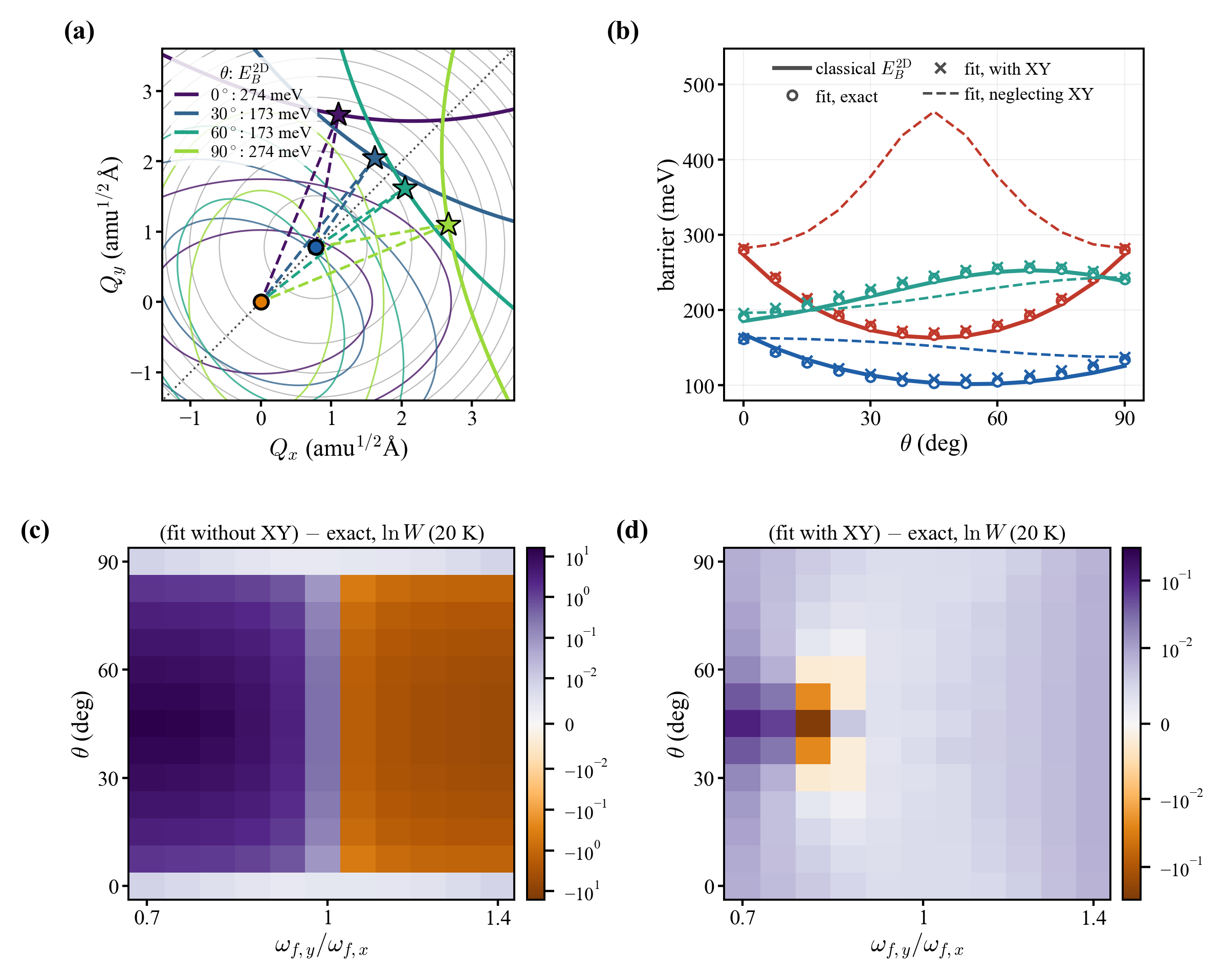}
  \caption{Rotated principal axes (Duschinsky rotation) for harmonic two-mode surfaces. (a) Surface with $\hbar\omega_{i,x},\hbar\omega_{i,y}=25,25$~meV and $\hbar\omega_{f,x},\hbar\omega_{f,y}=20,31$~meV at rotation angles $\theta=0$, $30$, $60$ and $90^\circ$ (color): contours of the initial surface (gray) and of the rotated final surface (color), crossing curves $S$ for $V_i(\textbf{Q})=V_f(\textbf{Q})$ (thick), minimum-crossing points $\mathbf Q^\ast$ (stars) with their barriers, and the paths from the initial minimum (blue) through $\mathbf Q^\ast$ to the final minimum (orange, dashed); the dotted line is the ray between the minima. (b) Classical barrier $E_B^{\rm 2D}$ against $\theta$ for three surfaces, with $\hbar\omega_{i,x},\hbar\omega_{i,y}=25,30$, $25,25$ and $22,34$~meV and $\hbar\omega_{f,x},\hbar\omega_{f,y}=30,35$, $20,31$ and $30,28$~meV respectively, and barriers fitted over $400$--$1500$~K to the exact rate (circles), to Eq.~(\ref{eq:dus-lnW}) (crosses) and to the separable form that neglects the $XY$ term (dashed). (c, d) Deviation of $\ln W$ from the exact rate at $20$~K over $\theta$ and the final-frequency ratio $\omega_{f,y}/\omega_{f,x}$, for the separable treatment (c) and for Eq.~(\ref{eq:dus-lnW}) (d), with $\hbar\omega_{i,x}=\hbar\omega_{i,y}=30$~meV, $(\hbar\omega_{f,x}\hbar\omega_{f,y})^{1/2}=30$~meV, $|\mathbf Q_0|=1.10$~amu$^{1/2}$\AA\ and $E_t=0.60$~eV.}
  \label{fig:dus}
\end{figure}
The coupling $K$ follows from a similar approach. Specifically, its two factors of $A$ in the trace of Eq.~(\ref{eq:dus-W}) each act at one endpoint, and hence $K$ is a second moment of the Gaussian form $\exp(-\tfrac12\mathbf u^{\rm T}M\mathbf u+J^{\rm T}\mathbf u+c_0)$ above, with mean given by $\boldsymbol\mu=M^{-1}J$ and covariance $M^{-1}$, which forces
\begin{equation}
  K(z)=\bigl[\mathbf g\cdot(\boldsymbol\mu_{\mathbf x}-\mathbf Q_0)\bigr]\bigl[\mathbf g\cdot(\boldsymbol\mu_{\mathbf y}-\mathbf Q_0)\bigr]+\mathbf g^{\rm T}\bigl(M^{-1}\bigr)_{\mathbf x\mathbf y}\mathbf g,
  \label{eq:dus-K}
\end{equation}
where the subscripts denote the $\mathbf x$ and $\mathbf y$ blocks of the matrices. For $\theta=0$, all blocks are diagonal, and $M$ separates along each vibrational mode, such that Eqs.~(\ref{eq:dus-F}) and (\ref{eq:dus-K}) reduce to the closed forms under a lack of inter-mode coupling. For $\theta\neq0$, such matrices nonetheless remain in closed form, as only quadratic potentials are required. For corroboration, Eq.~(\ref{eq:dus-F}) agrees with the closed forms for individual modes to within $10^{-14}$ at $\theta=0$, and with a direct diagonalization of both two-dimensional Hamiltonians in a product oscillator basis to within $10^{-5}$ at $\theta\neq0$.

We test Eq.~(\ref{eq:dus-lnW}) on three surfaces with $\theta$ between $0$ and $90^\circ$ in steps of $7.5^\circ$ (Fig.~\ref{fig:dus}), with classical barriers obtained by minimizing $V_i$ on the crossing curve $S$. The rotation contribution from $\theta$ itself modulates $E_B^{\rm 2D}$ by up to $111$~meV, between $163$ and $274$~meV on a single surface (Fig.~\ref{fig:dus}(b)). Barriers fitted to the rate of Eq.~(\ref{eq:dus-lnW}) over $400$--$1500$~K lie within $5.3$~meV of those fitted to the exact rate, and the rate itself agrees with the exact contour integral of Eq.~(\ref{eq:dus-W}) to within $0.012$ in $\ln W$ between $20$ and $100$~K, $0.018$ at $300$~K and $0.057$ at $1200$~K \textit{across all sampled angles}. Neglecting the term in $Q_xQ_y$, and hence retaining only the diagonal of $K_f(\theta)$ in the separable analysis, leads to errors of up to $9.5$ in $\ln W$ at $20$~K and up to $301$~meV in the fitted barrier (Fig.~\ref{fig:dus}(c-d)). Over a map of $\theta$ and $\omega_{f,y}/\omega_{f,x}$ between $0.7$ and $1.4$ at $20$~K, Eq.~(\ref{eq:dus-lnW}) reproduces the exact rate to a median of $0.006$ in $\ln W$, with its largest deviation, $0.28$, where the rotation raises $E_B^{\rm 2D}$ above $1$~eV, whereas neglecting the rotation leads to discrepancies of up to $15.5$ in $\ln(W)$.

\section{CdTe Vacancies}\label{sec:cdte}

Finally, we discuss the parameter choices and reference values for the CdTe:$V_{\text{Cd}}$ calculation. All structures, energies, and electron-phonon couplings are reproduced from the parameters given by  Ref.~\cite{Kavanagh2021} (DOI 10.5281/zenodo.4541602), including single-point energies of $V_{\rm Cd}^{-1}$ and $V_{\rm Cd}^{0}$, computed using hybrid functionals along the displacements from the $C_{3v}$ minimum of $V_{\rm Cd}^{-1}$ to the ground state corresponding to the Te dimer, as well as the displacement to the $C_{2v}$
bipolaron of $V_{\rm Cd}^{0}$ (Table~\ref{tab:dft}). Level alignments to place the PES on a common energy scale give the $V^{-1}+h^+$ energy minimum at $1.499$~eV, the dimer at $1.016$~eV and the bipolaron at $1.481$~eV. We also assume electron-phonon couplings $g_\parallel=2.1\times10^{-2}$ with $\parallel$ indicating the line between the initial state and the Te dimer and $g_\perp=3.1\times10^{-2}$~eV\,amu$^{-1/2}$\AA$^{-1}$, with $\perp$ indicating the line to the bipolaron. The directions of these two lines will span a coordinate plane, which we will traverse using the coordinates $\textbf{Q}_{\perp}, \textbf{Q}_{\parallel}$ defined below.

\begin{table}[h]
\caption{DFT energies used for CdTe:$V_{\rm Cd}$ (Ref.~\cite{Kavanagh2021}), in meV relative to the minimum of each
set, at fractions $q$ of the path from the $C_{3v}$ minimum ($q=0$) to the dimer or bipolaron ($q=1$); i.e. coordinates $(Q_\parallel=q\,|\Delta\mathbf Q_D|,  Q_\perp=q\,|\Delta\mathbf Q_B|)$.}
\label{tab:dft}
\footnotesize
\begin{ruledtabular}
\begin{tabular}{rcccc}
$q$ & dimer line, $V^{-1}$ & dimer line, $V^{0}$ & bipolaron line, $V^{-1}$ & bipolaron line, $V^{0}$\\ \hline
$-1.0$ & 62383.4 & -- & 380.4 & --\\
$-0.6$ & 10105.0 & -- & 132.2 & --\\
$-0.4$ & 2851.2 & -- & 57.2 & --\\
$-0.3$ & 1296.1 & -- & 31.5 & --\\
$-0.2$ & 469.4 & -- & 13.5 & --\\
$-0.1$ & 96.9 & -- & 3.0 & --\\
$0.0$ & 0.0 & -- & 0.0 & --\\
$0.1$ & 62.7 & -- & 4.4 & --\\
$0.2$ & 198.7 & -- & 16.2 & --\\
$0.3$ & 346.2 & -- & 35.2 & --\\
$0.4$ & 467.8 & -- & 61.5 & --\\
$0.6$ & 635.6 & 773.7 & 135.2 & --\\
$0.7$ & -- & 557.8 & -- & 12.7\\
$0.8$ & 852.7 & 310.8 & -- & 4.4\\
$0.9$ & -- & 93.5 & -- & 0.0\\
$1.0$ & 1375.3 & 0.0 & 358.7 & 0.5\\
$1.1$ & -- & 186.4 & -- & 6.4\\
$1.2$ & -- & 925.7 & -- & 18.4\\
$1.3$ & -- & 2703.6 & -- & 36.8\\
$1.4$ & -- & 6385.3 & -- & 62.2\\
$1.6$ & -- & 27115.0 & -- & 134.9\\
$2.0$ & -- & 207505.4 & -- & 373.3\\
\end{tabular}
\end{ruledtabular}
\end{table}

\textit{Geometry}. We compute the capture rates along lines from the equilibrium geometry of the initial state to either of the two final states; following Ref.~\cite{Kavanagh2021}, such rates are evaluated in a zinc-blende supercell with $64$ sites with $a=13.087$~\AA \ and one Cd vacancy, 63 atoms (31 Cd, 32 Te). Both systems begin from the $C_{3v}$ minimum of $V_{\rm Cd}^{-1}$. The bipolaron calculation uses a distinct orientation of the supercell, but we can map it onto the frame of the dimer calculation by searching the $48$ signed permutation matrices of the cubic group and lattice translations $\mathbf t$ that leave Cd sites invariant. We find the transformation $(R,\mathbf t)$ with the smallest root-mean-square (RMS) residual between the two $C_{3v}$ structures, namely $2\cdot 10^{-15}$~\AA\ (which can be considered as exact, particularly due to floating point arithmetic used in the calculation). The minimum such residual results from the permutation map $R$ sending $(x, y,z) \to (x, -z, -y)$ and the lattice translation $\mathbf t=(a/2,a/2,a/2)$ with $a/2=6.543$~\AA; in this situation, the two configuration coordinates are orthogonal to within $0.3^{\circ}$. 

\begin{figure}[t]
  \centering
  \includegraphics[width=0.88\linewidth]{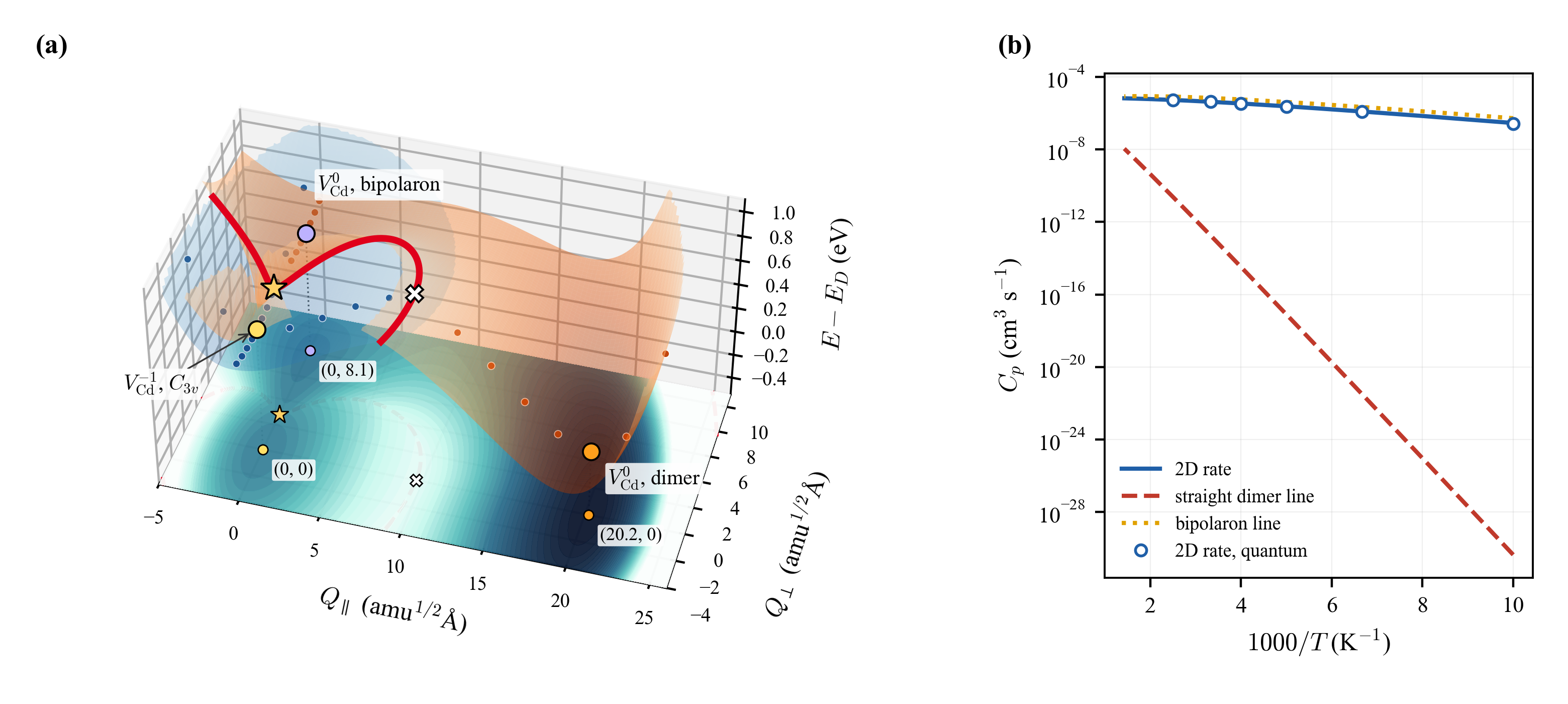}
  \caption{CdTe:$V_{\rm Cd}$ classical-limit capture rates and illustration. (a) Full 3D defect geometry, with the $(Q_{\perp}, Q_{\parallel})$-plane indicated, and the interpolated potential energy surfaces in blue and orange. Dots denote DFT-calculated energy values, with the $V_{\rm Cd}^0$ state; the $V_{\rm Cd}^{-1}, C_{3v}$ dimer; and the $V_{\rm Cd}^0$ bipolaron all identified. We also indicate projections onto the 2D $(Q_{\perp}, Q_{\parallel})$-capture plane. (b) $C_p(T)$ for (i) the line through the bipolaron (dotted), (ii) the exact quantum rate (\ref{sm-textref1}, circles), and (iii) the high-temperature form (solid blue), against the one-dimensional dimer line (red).}
  \label{fig:cdte3d}
\end{figure}

Since Cd and Te have distinct effective masses, we define our configuration coordinate space for product $X\in\{D,B\}$ (dimer $D$, bipolaron $B$) by $\Delta\mathbf Q_X=(\sqrt{m_a}\,\mathbf u^X_a)_{a=1}^{63}$ over atoms $a$ with effective masses $m_a$, such that $\mathbf u^X_a$ gives the physical displacement after accounting for periodic boundary conditions. We may then write
\begin{equation}
  \cos(\theta) =\frac{\Delta\mathbf Q_D\cdot\Delta\mathbf Q_B}{|\Delta\mathbf Q_D||\Delta\mathbf Q_B|}=\sum_a \frac{m_a\,\mathbf u^D_a\cdot\mathbf u^B_a}{|\Delta\mathbf Q_D||\Delta\mathbf Q_B|}.
  \label{eq:cos}
\end{equation}
Evaluating $|\Delta\mathbf Q_D|=20.22$, $|\Delta\mathbf Q_B|=8.12$~amu$^{1/2}$\AA\, we determine $\cos(\theta)=0.005$, so that the two configuration coordinates are orthogonal to within $0.3^\circ$. We take $Q_\parallel$ along $\Delta\mathbf Q_D$ and $Q_\perp$ along the component of $\Delta\mathbf Q_B$ orthogonal to it, which therefore implies that the $C_{3v}$ minimum, the dimer state, and the bipolaron state lie at the coordinates $(0,0)$, $(20.22,0)$ and $(0.04,8.12)$~amu$^{1/2}$\AA\ in the $(\textbf{Q}_{\parallel}, \textbf{Q}_{\perp})$-plane. See Figure \ref{fig:cdte3d}(a) for the resulting coordinate plane.

We briefly discuss the origins of this orthogonality relationship. In short, it arises from the distribution of displacements for the dimer and bipolaron states over atoms in a unit cell. For instance, if we take $f^X_a=m_a|\mathbf u^X_a|^2/|\Delta\mathbf Q_X|^2$ to be the fraction of the coordinate $|\Delta\mathbf Q_X|^2$ that is contributed by atom $a$, Cauchy-Schwarz gives
\begin{equation}
  |\cos(\theta)|=\Bigl|\sum_a \frac{m_a\,\mathbf u^D_a\cdot\mathbf u^B_a}{|\Delta\mathbf Q_D||\Delta\mathbf Q_B|} \Bigr|\le\sum_a \left| \frac{m_a\,\mathbf u^D_a\cdot\mathbf u^B_a}{|\Delta\mathbf Q_D||\Delta\mathbf Q_B|}\right|\le\sum_a\bigl(f^D_af^B_a\bigr)^{1/2}
  \label{eq:csbound}
\end{equation}
such that the middle and final bounds give $\theta \ge 83.4^{\circ} \ge 74.5^{\circ}$. While these bounds are looser than the direct value $\theta = 89.7^{\circ}$, such bounds nonetheless provide a strong rationale for orthogonality. Firstly, the final inequality depends only on the \textit{motion} of the atoms. Specifically, the \textit{dimer} state forms on the ligand Te at $2.91$~\AA\ from the vacancy center and one of the three atoms $2.63$~\AA\ away, whereas the \textit{bipolaron} localizes on a different ligand Te and three second-shell Cd atoms. In particular, there is no atom $a$ for which the dimer-relevant motion $f^D_a$ and bipolaron-relevant motion $f^B_a$ both exceed $0.05$; this argument alone gives $\theta \ge 74.5^\circ$. The additional bound invokes the \textit{direction} of movement, since, for the few atoms that participate in transitions, the local displacement vectors for the dimer and bipolaron paths point at sharp angles to each other, giving $\theta \ge 83.4^{\circ}$. The tightest bound, $\theta = 89.7^{\circ}$, arises from additional aggregate cancellations among atoms within the bulk cell.

\paragraph*{Surfaces.} Along each axis for $\textbf{Q}_{\perp}, \textbf{Q}_{\parallel}$, we define one-dimensional profiles of the initial ($i$) and final ($f$) surfaces as functions of $\varrho$, the (signed) distance from the $C_{3v}$ minimum along each axis. That is, $g_\parallel(\varrho)$ provides the energy at $(Q_\parallel,Q_\perp)=(\varrho,0)$ and $g_\perp(\varrho)$ that at $(0,\varrho)$. We therefore take $g^i_\parallel(\varrho)$ as a cubic spline in $V^{-1}$ across $\varrho \in [-20.22, 20.22]$, $g^i_\perp(\varrho)$ as a cubic spline in $V^{-1}$ across $\varrho \in [-8.12, 8.12]$; for final surfaces, we take $g^f_\parallel(\varrho)  =D_e\bigl[1-e^{-a(\varrho-Q_D)}\bigr]^2$ (where $D_e$, in eV, is the depth of the Morse curve describing the $V^0$ surface), translated upwards by the energy $E_D$ of the dimer state, and $g^f_\perp(\varrho)$ to be the spline of $V^0$ on $[5.68, 16.23]$, shifted upwards by the energy of the bipolaron. The splines interpolate through points in Table~\ref{tab:dft}, taking $D_e=1.7646$~eV, $a=-0.1348$~amu$^{-1/2}$\AA$^{-1}$, $Q_D=20.22$~amu$^{1/2}$\AA\
\cite{Kavanagh2021}. 

We continue the splines outside their defined ranges as 
$g(\varrho_*)+g'(\varrho_*)(\varrho-\varrho_*)+\tfrac12\max[g''(\varrho_*),0](\varrho-\varrho_*)^2$, for endpoint $\varrho_*$, and write the two-dimensional initial ($i$) and final ($f$) surfaces as
\begin{equation}
    V_{i,f} (Q_\parallel,Q_\perp)=c(\varphi)\,g^{i,f}_\parallel\bigl(\mathrm{sgn}(Q_\parallel)\,r\bigr)
  +\bigl[1-c(\varphi)\bigr]\,g^{i,f}_\perp\bigl(\mathrm{sgn}(Q_\perp)\,r\bigr)
  \label{eq:angular}
\end{equation}
where $c(\varphi) =|\cos(2 \varphi)|^{2P}$ for constant $P \in \{0.5, 1, 2\}$, $r = (Q_\parallel^2+Q_\perp^2)^{1/2}$, and $\varphi$ is such that $\tan\varphi=Q_\perp/Q_\parallel$. Along each of our axes, Eq.~(\ref{eq:angular}) reduces to the corresponding curves $g_{\perp}(\varrho), g_{\parallel}(\varrho)$, and hence we have a smooth interpolation of the DFT-calculated surfaces. Note that $P$ controls the leading-order coupling of the parallel profile, given by $|Q_\parallel|^{2P}$, near the  $Q_\perp$ axis, where the minimum-energy crossing lies.

The curvatures of the profiles at their minima, $k_{\perp}, k_{\parallel}=g_{\perp}'', g_{\parallel}''$, and the corresponding energies $\hbar\omega=\hbar k^{1/2}$, are thus $k_\parallel=0.0381$ (with energy $12.6$~meV) and $k_\perp=0.0113$ (with energy $6.9$~meV) at the initial $C_{3v}$ state, and $0.0642$ ($16.4$~meV) for the dimer and $0.0082$ ($5.9$~meV) for the bipolaron basin of $V^0$, so that $\hbar\omega/k_BT \in [0.23, 0.63]$ at $300$~K. The vertical energies, which play the role of reorganization energies along each coordinate axis, are $1.375$~eV (given by $V^{-1}$ at the dimer basin) and $1.541$~eV ($V^0$ at the $C_{3v}$ basin) along the dimer line, and $0.359$ and $0.154$~eV, respectively, on the bipolaron line. The minimum-energy crossing point on $\textbf{Q}_{\parallel}$ lies at $(Q_\parallel, Q_{\perp}) =(9.61, 0)$, giving a barrier of $538$~meV, and the minimum-energy crossing point on the axis $\textbf{Q}_{\perp}$ lies at $(Q_\parallel, Q_{\perp}) =(0, 2.84)$, giving a barrier of $47.5$~meV; refer to the marked points on Fig.~\ref{fig:cdte3d}(a).

\paragraph*{Classical limit.} We note that, since  $\hbar\omega/k_BT<1$, we can evaluate rates suitably using the asymptotic form of \meq{9} on a $0.02$~amu$^{1/2}$\AA\ grid, where we broaden the $\delta$-function by a Gaussian of standard deviation $\sigma$. Calculated capture rates vary by at most $0.1\%$ between $\sigma=4$, $2$ and $1$~meV; we accordingly set $\sigma = 1~$meV for specificity. We observe that the barrier energy, and hence the straight-line comparison, does not depend on the choice of the power-law scaling term $P$ for our surface interpolations, due to the enforced orthogonality of the two routes. Finally, we note that the overall prefactor depends on $P$; at $300$~K the plane rate is $0.19$, $0.62$ and $1.08$ multiplied by the bipolaron rate, for $P \in \{0.5, 1, 2\}$ respectively (Fig.~\ref{fig:cdte3d}).

We also verified our computations with the complete quantum calculation, in which we evaluate the rate from \meq{8} as $W(T)=\sum_mw_m\langle A\chi_m|\delta_\sigma(E_m-H_f)|A\chi_m\rangle$ with $A=g_\parallel Q_\parallel+g_\perp Q_\perp$, such that $\chi_m$ are the eigenstates of the separable $V^{-1}$ and $\delta_\sigma$ (with $\sigma=5$~meV) is applied to $H_f$ on a $300\times170$ grid. The spectral function is evaluated with the kernel polynomial method~\cite{Weisse2006}; specifically, we (i) rescale $H_f$ to $\tilde H=(H_f-b)/a$, for suitable constants $a, b$ such that the spectrum of $H_f$ lies in $[-1,1]$, and (ii) evaluate the moments of the $k$-th Chebyshev polynomial $T_k$ by $\mu_k=\langle A\chi_m |T_k(\tilde H)|A\chi_m  \rangle$ using the recursion relationship $T_{k+1}(\tilde H)v=2\tilde H\,T_k(\tilde H)v-T_{k-1}(\tilde H)v$, and hence we avoid explicit diagonalization of $H_f$. We also reconstruct the broadened $\delta$-function as $\langle v|\delta_\sigma(E-H_f)|v\rangle=\bigl[\mu_0+2\sum_{k\ge1}g_k\mu_kT_k(\tilde E)\bigr]/\pi a\sqrt{1-\tilde E^2}$, with $\tilde E=(E-b)/a$ and a Gaussian damping $g_k=e^{-(k\sigma/a)^2/2}$ (Ref.~\cite{Weisse2006}). At $P=1$, the quantum rate reproduces the high-temperature estimate of \meq{9} to within $7\%$ across 100--400~K (Fig.~\ref{fig:cdte3d}).

\end{document}